\documentclass[12pt,letterpaper]{article}
\usepackage{amsmath,amssymb,amsthm,natbib}
\usepackage{geometry,booktabs,graphicx}
\usepackage[T1]{fontenc}
\usepackage{lmodern}
\usepackage{tikz}
\usetikzlibrary{arrows.meta,positioning}
\usepackage{xcolor}
\usepackage{caption}
\usepackage{listings}

\newtheorem{theorem}{Theorem}

\newtheorem{corollary}{Corollary}
\theoremstyle{definition}
\newtheorem{definition}{Definition}
\newtheorem{example}{Example}
\theoremstyle{remark}

\usepackage{longtable}
\usepackage{array}
\usepackage{enumitem}
\usepackage{algorithm}
\usepackage{algpseudocode}
\usepackage{needspace}
\usepackage{placeins}
\usepackage[hidelinks]{hyperref}

\newcommand{\spacingset}[1]{\renewcommand{\baselinestretch}{#1}\small\normalsize}
\newenvironment{jasaalgorithm}{%
  \par\Needspace{6\baselineskip}\addvspace{\baselineskip}%
  \captionsetup{type=algorithm,font=normalsize}%
  \hrule\nopagebreak[4]%
}{%
  \par\nopagebreak[4]\hrule\addvspace{\baselineskip}%
}

\newcommand{\KL}[2]{D_{\mathrm{KL}}\!\left(#1\;\|\;#2\right)}
\newcommand{\blambda}{\boldsymbol{\lambda}}
\newcommand{\btheta}{\boldsymbol{\theta}}

\newcommand{\E}{\mathbb{E}}
\newcommand{\F}{\mathcal{F}}
\newcommand{\FCloc}{\mathrm{FC}_{\mathrm{loc}}}
\newcommand{\FCint}{\mathrm{FC}_{\mathrm{int}}}
\newcommand{\Var}{\operatorname{Var}}
\newcommand{\Prob}{\mathbb{P}}
\newcommand{\ind}{\mathrel{\perp\!\!\!\perp}}

\let\SPIDRref\ref
\let\SPIDReqref\eqref

\title{Learning from Additional Data under Bayesian Non-Identifiability: Two Neural Diagnostics}
\author{Qi Wang \qquad Emily N.\ Peterson\\[0.5ex]
    \small Department of Biostatistics and Bioinformatics, Emory University}
\date{}

\begin{document}
\spacingset{1.2}
\begingroup
\spacingset{1}
\maketitle
\endgroup

\begin{abstract}
\spacingset{1}
\normalsize
In latent-variable models, baseline data may identify parameter combinations while leaving their components unresolved. We develop two complementary Bayesian diagnostics to assess what an additional data source, called an anchor, contributes. Fiber Contraction (FC) compares the conditional posterior variance of a scientific target before and after adding the anchor, holding the parameter combinations fixed. Its integrated version averages both variances over the same anchored posterior distribution of these combinations. Source-Partitioned Information Decomposition for Recoverability (SPIDR) decomposes the total posterior Kullback--Leibler divergence into marginal and conditional contributions and reports the share of the posterior update attributable to learning about the unresolved components. We estimate conditional variances by two-stage neural regression and KL divergences by neural density-ratio estimation along a temperature path. We derive mutual information representations of the expected KL contributions and sufficient conditions for integrated FC to converge to zero as anchor data accumulate. Simulations vary anchor sample size, composite likelihood, prior specification, and allocation between composite and direct measurements. Applications in disease surveillance, structural econometrics, isotope mixing, and ODE-based mechanistic models show that a large share of the posterior update can occur within fibers alongside limited gains in precision for a particular target.
\end{abstract}

\noindent\textit{Keywords:} Partial identification, Neural network regression, Conditional variance, Density-ratio estimation, Kullback--Leibler divergence
\clearpage

\section{Introduction}
\label{sec:intro}

Non-identifiability arises in Bayesian latent-variable models when the observation process informs combinations of parameters without distinguishing their components. Examples include prevalence and diagnostic sensitivity in surveillance and testing \citep{joseph1995bayesian, branscum2005estimation, gustafson2003measurement, hui1980estimating, dendukuri2001bayesian, garrett2000latent, jones2010identifiability}, occupancy and detection in ecology \citep{mackenzie2002estimating, royle2008hierarchical, tyre2003improving}, true exposure and measurement error \citep{carroll2006measurement, richardson1993bayesian}, and incidence and reporting in epidemic models \citep{deo2021new, bhaduri2022extending, gamado2014modelling}. Precise estimation of the observable composite need not imply precise estimation of the scientific target. Under \textbf{partial identification}, the observed-data distribution restricts the latent components to an admissible set without uniquely determining them. \textbf{Recoverability} concerns how much additional information reduces uncertainty about those components, conditional on the model and prior.

Partial-identification theory characterizes identified sets and inference under incomplete information \citep{manski2003partial, tamer2010partial, molinari2020microeconometrics}. Bayesian treatments examine posterior behavior, prior dependence, and uncertainty quantification \citep{poirier1998revising, gustafson2010bayesian, gustafson2012credible, moon2012bayesian, florens2021revisiting}, including whether posterior variation within an identification region is informative \citep{gustafson2014shape}. Transparent reparameterizations separate identified and nonidentified directions \citep{richardson2011transparent, lee2024issues}, while profile likelihoods, parameter redundancy, and local sensitivity help diagnose structural or practical nonidentifiability \citep{catchpole1997detecting, raue2009structural, gutenkunst2007universally, wieland2021structural}.

Additional sources, such as validation samples, external measurements, and multiple imperfect tests, can inform otherwise unidentified components \citep{hui1980estimating, joseph1995bayesian, dendukuri2001bayesian, richardson1993bayesian, gustafson2003measurement, carroll2006measurement}. Their contribution may concern the observable composite, its latent decomposition, or both. Our focus is on post-fit diagnostics that quantify this distinction and the resulting change in uncertainty about a specified latent target.

We call an additional source a \textbf{candidate anchor} and the set of parameter configurations with the same composite value an \textbf{identification fiber}. \emph{Fiber Contraction (FC)} compares conditional posterior variances of a prespecified target with and without the anchor within a fixed fiber; an integrated version summarizes this comparison over fibers. \emph{Source-Partitioned Information Decomposition for Recoverability (SPIDR)} measures the share of the joint posterior KL update for the parameter state attributable to within-fiber learning rather than learning about the composite. Neither diagnostic requires the anchor to point-identify the latent components. We establish mutual-information identities for the expected KL components and sufficient conditions for integrated FC contraction, and illustrate the diagnostics through simulations and applications in disease surveillance, structural econometrics, isotope mixing, and predator interference.

Some posterior quantities are difficult to estimate directly from Markov chain Monte Carlo (MCMC) output. For example, suppose we have joint draws of two parameters, $\alpha$ and $\beta$. If $\beta$ is continuous, there are generally no draws at a prespecified value $\beta=b$ from which to estimate the conditional variance of $\alpha$. One computational contribution of this work is to use neural networks fitted to posterior draws to estimate the within-fiber conditional variances required for FC and the Kullback--Leibler divergences underlying SPIDR.

Section~\ref{sec:framework-revised} develops the framework and FC. Section~\ref{sec:spidr-revised} introduces SPIDR and its joint interpretation with FC. Section~\ref{sec:simulation-main} presents the main simulation results, Section~\ref{sec:applications} presents the applications, and Section~\ref{sec:discussion} discusses interpretation and limitations. Appendices~\SPIDRref{app:fcproofs} and~\SPIDRref{app:spidrproofs} provide proofs and computational methods for FC and SPIDR, respectively. Appendix~\SPIDRref{app:simulation-computation} gives simulation settings and computation, and Appendix~\SPIDRref{app:applications} gives application models and computational details.

\section{Recoverability Framework for Latent Decomposition Models}
\label{sec:framework-revised}

\subsection{Composite Parameters and Identification Fibers}

Let $\btheta\in\Theta\subseteq\mathbb R^d$ collect the unknown parameters and latent components of the composite-data model. Parameters introduced only by an anchor are denoted by $\eta$ and are excluded from $\btheta$. Define the lower-dimensional composite
\begin{equation}
  \blambda={\mathcal H}(\btheta),
  \qquad
  \Lambda:={\mathcal H}(\Theta)\subseteq\mathbb R^{d_\lambda},
  \qquad d_\lambda<d,
  \label{eq:revised-composite}
\end{equation}
where ${\mathcal H}$ is the known measurable map specified by the observation model and may depend on only a subset of the coordinates of $\btheta$. Its identification fiber is
\begin{equation}
  \F_{\blambda}=\{\btheta\in\Theta:{\mathcal H}(\btheta)=\blambda\}.
  \label{eq:revised-fiber}
\end{equation}

Write the random data as $Y=(Y_{\rm cmp},Y_a)$, with observed realizations $(y_{\rm cmp},y_a)$. The sampling density of the \textbf{composite-only data} $Y_{\rm cmp}$ depends on $\btheta$ exclusively through $\blambda$:
\begin{equation}
p_{\rm cmp}(y_{\rm cmp}\mid\btheta)=p_{\rm cmp}\{y_{\rm cmp}\mid {\mathcal H}(\btheta)\}
=p_{\rm cmp}(y_{\rm cmp}\mid\blambda).
\label{eq:revised-composite-data}
\end{equation}
Additional composite-only observations can improve estimation of $\blambda$ but cannot distinguish configurations within a fiber; no particular distributional form is required.

\begin{figure}[H]
\spacingset{1}
\centering
\includegraphics[
  width=0.70\textwidth,
  height=0.35\textheight,
  keepaspectratio
]{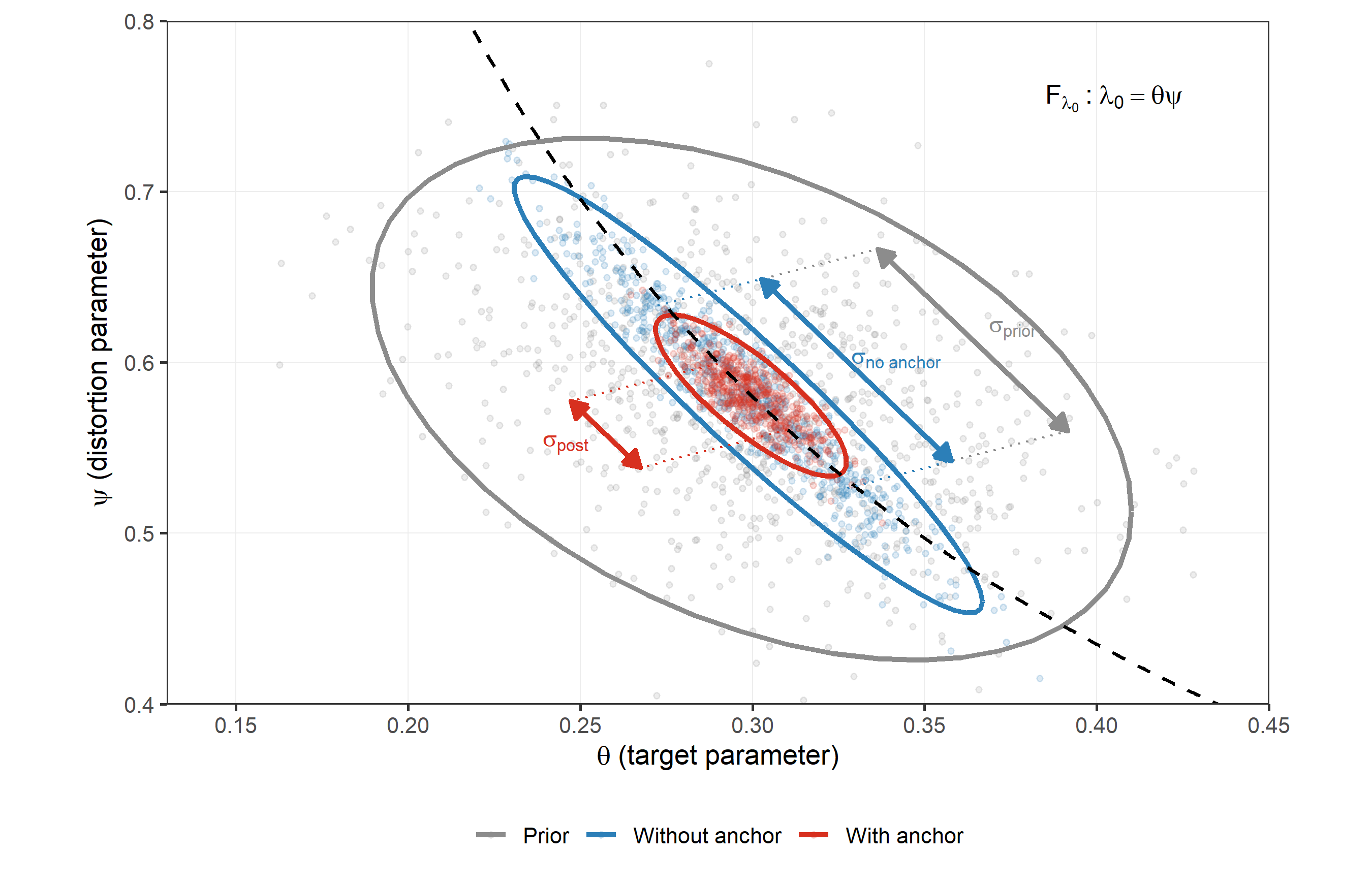}
\caption{Schematic illustration of the role of anchor data. The dashed curve (fiber) contains parameter pairs with the same product $\lambda=\theta\psi$. Gray, blue, and red contours represent the prior, composite-only posterior, and composite-plus-anchor posterior. The blue contour illustrates concentration near a fiber with substantial remaining uncertainty along it; the red contour illustrates additional within-fiber concentration supplied by an anchor.}
\label{fig:fiber-geometry}
\end{figure}

The \textbf{anchor data} $Y_a$ have a likelihood contribution $p(y_a\mid\btheta,y_{\rm cmp})$ that may vary within a fiber. Any anchor-only parameters $\eta$ are integrated out in this likelihood under their composite-only conditional distribution. FC and SPIDR concern the resulting distributions of the parameter state $\btheta$. The anchor need not distinguish every configuration within a fiber, so within-fiber learning does not necessarily imply point identification. Figure~\ref{fig:fiber-geometry} illustrates this distinction for $\lambda=\theta\psi$.

\subsection{Fiber Contraction}
\label{sec:fiber-contraction-revised}
Let $\tilde{\theta}=g(\btheta)\in\mathbb R$ be a prespecified, scientifically meaningful scalar target. FC compares the conditional posterior variances of $\tilde{\theta}$ with and without anchor data at the same composite value $\blambda$. Holding $\blambda$ fixed isolates changes in within-fiber uncertainty from changes in uncertainty about the composite. By \eqref{eq:revised-composite-data},
\[
p(\btheta\mid\blambda,y_{\rm cmp})=p(\btheta\mid\blambda),
\]
so the conditional prior provides the within-fiber baseline.

\subsubsection{Definition and Interpretation}
\label{sec:fc-univariate}

\begin{definition}[Local Fiber Contraction]
\label{def:revised-local-fc}
If $0<\Var(\tilde{\theta}\mid\blambda,y_{\rm cmp})<\infty$ and $\Var(\tilde{\theta}\mid\blambda,y_{\rm cmp},y_a)<\infty$, define
\begin{equation}
  \FCloc(\blambda;y_{\rm cmp},y_a)=
  \frac{\Var(\tilde{\theta}\mid\blambda,y_{\rm cmp},y_a)}
       {\Var(\tilde{\theta}\mid\blambda,y_{\rm cmp})}.
  \label{eq:revised-local-fc}
\end{equation}
Values below one indicate contraction, one indicates unchanged conditional variance, and values above one indicate expansion. FC is unchanged by shifts and nonzero linear rescalings of $\tilde{\theta}$, but may differ under nonlinear transformations.
\end{definition}

\begin{definition}[Integrated Fiber Contraction]
\label{def:revised-integrated-fc}
Provided the integrals are finite and the denominator is positive, define
\begin{align}
\FCint(y_{\rm cmp},y_a)
&=
\frac{
\int \Var(\tilde{\theta}\mid\blambda,y_{\rm cmp},y_a)
p(\blambda\mid y_{\rm cmp},y_a)\,d\blambda
}{
\int \Var(\tilde{\theta}\mid\blambda,y_{\rm cmp})
p(\blambda\mid y_{\rm cmp},y_a)\,d\blambda
}\label{eq:revised-integrated-fca}\\[6pt]
&=
\frac{
\int \FCloc(\blambda;y_{\rm cmp},y_a)
\Var(\tilde{\theta}\mid\blambda,y_{\rm cmp})
p(\blambda\mid y_{\rm cmp},y_a)\,d\blambda
}{
\int \Var(\tilde{\theta}\mid\blambda,y_{\rm cmp})
p(\blambda\mid y_{\rm cmp},y_a)\,d\blambda
}.\label{eq:revised-integrated-fc2}
\end{align}
\end{definition}

Both variances are averaged over the same anchored marginal $p(\blambda\mid y_{\rm cmp},y_a)$, so their contrast is not confounded with changing fiber weights. Equivalently, it is an average of local FC with weights proportional to the baseline conditional variance times the anchored fiber density. 

\begin{theorem}[No Within-Fiber Anchor Information]
\label{thm:revised-composite-only-fc}
Suppose the anchor likelihood depends on $\btheta$ only through $\blambda={\mathcal H}(\btheta)$, such that
\begin{equation}
p(y_a\mid\btheta,y_{\rm cmp})=p(y_a\mid {\mathcal H}(\btheta),y_{\rm cmp})
\end{equation}
on the support of $p(\btheta\mid y_{\rm cmp})$, and both posteriors are proper. Then the anchor leaves the conditional posterior within each fiber unchanged, up to $p(\blambda\mid y_{\rm cmp},y_a)$-null sets. Consequently, $\FCloc(\blambda;y_{\rm cmp},y_a)=1$ almost everywhere where defined, and $\FCint(y_{\rm cmp},y_a)=1$ whenever defined.
\end{theorem}

The converse fails: an anchor can change the conditional distribution without changing the target variance. At fixed $\blambda$ and $y_{\rm cmp}$, how much of the current uncertainty about $\tilde{\theta}$ do we expect the anchor to resolve? By the law of total variance, the expected reduction in posterior variance of $\tilde{\theta}$ equals the variance of its updated posterior mean across possible anchor datasets drawn from $p(y_a\mid\blambda,y_{\rm cmp})$. Thus, when the baseline variance is finite and positive, local FC is at most one on average over these datasets. For a particular observed anchor dataset, local FC can exceed one. Appendix~\SPIDRref{app:fc-no-information} gives the proof and posterior-predictive averaging argument; Appendix~\SPIDRref{app:fc-limitations} gives counterexamples.

\subsubsection{Asymptotic Properties of Integrated Fiber Contraction}
\label{sec:fc-asymptotic}
\label{sec:grouped-exp-anchor}

Fix $y_{\rm cmp}$ and the prior. Let $\btheta_0$ be the true state, $\tilde{\theta}_0=g(\btheta_0)$, and $P_0$ the repeated-sampling law of an expanding anchor dataset $Y_a^{({n_{\rm anc}})}$ generated at $\btheta_0$, where ${n_{\rm anc}}$ indexes sample size or information. Write $p_{n_{\rm anc}}(\blambda)=p(\blambda\mid y_{\rm cmp},Y_a^{({n_{\rm anc}})})$.
Here, $\xrightarrow{P_0}$ denotes convergence in probability under $P_0$ as $n_{\rm anc}\to\infty$.

\begin{theorem}[Integrated FC under Target Concentration]
\label{thm:fc-consistency}
Suppose the baseline and anchored posteriors are proper and $\FCint$ is well defined. If
\[
 \E\{(\tilde{\theta}-\tilde{\theta}_0)^2\mid y_{\rm cmp},Y_a^{({n_{\rm anc}})}\}\xrightarrow{P_0}0,
\]
and its denominator
\[
 D_{n_{\rm anc}}=\int\Var(\tilde{\theta}\mid\blambda,y_{\rm cmp})p_{n_{\rm anc}}(\blambda)\,d\blambda
\]
satisfies $P_0(D_{n_{\rm anc}}\ge d_0)\to1$ for some fixed $d_0>0$, then
\begin{equation}
 \FCint(y_{\rm cmp},Y_a^{({n_{\rm anc}})})\xrightarrow{P_0}0.
 \label{eq:fc-integrated-limit}
\end{equation}
\end{theorem}

Neither the parameter state nor the fiber index must concentrate at a point; the proof is in Appendix~\SPIDRref{app:fc-conditions}. For finite-dimensional exponential-family anchors, posterior consistency of the natural parameter implies the required mean-square convergence for targets that are bounded continuous functions of that natural parameter. The formal corollary in Appendix~\SPIDRref{app:grouped-exp-proof} also requires the stated denominator condition and provides the binomial example.

\subsubsection{Computation of FC}
\label{sec:fc-computation}

Computing FC requires the posterior variance of $\tilde{\theta}$ conditional on $\blambda$ and the observed data, with uncertainty in the remaining components of $\btheta$ integrated out. Direct evaluation may therefore require high-dimensional integration. Instead, we estimate the required conditional moments from joint Bayesian posterior samples: each draw $\btheta^{(s)}$ supplies a paired observation $\blambda^{(s)}=\mathcal H(\btheta^{(s)})$ and $\tilde{\theta}^{(s)}=g(\btheta^{(s)})$. Using $\blambda$ as the sole regression input targets moments that average over the conditional posterior distribution of the remaining parameters, avoiding explicit evaluation of these integrals.

We apply a two-stage neural network procedure separately to the samples from each posterior. The first-stage network regresses $\tilde{\theta}$ on $\blambda$ to estimate the conditional mean. The second-stage network regresses the resulting squared residuals on $\blambda$ to estimate the conditional variance. This construction follows the residual-based approach to conditional variance estimation of \citet{fan1998efficient}, with neural networks used for both regression stages; related estimators based on ReLU networks are studied by \citet{padilla2024confidence}. Both variance functions are averaged at the same anchored-posterior composite draws, and the ratio of the anchored to baseline averages estimates integrated FC. The complete computational algorithm and cross-validation details are given in Appendix~\SPIDRref{app:fc-computation}, with network structure specifications in Appendix~\SPIDRref{app:neural-fc}.

\section{Source-Partitioned Information Decomposition for Recoverability}
\label{sec:spidr-revised}

Whereas FC quantifies changes in posterior uncertainty about a latent target within identification fibers following the incorporation of anchor data, additional data may also change the posterior distribution of the composite parameter and redistribute posterior mass within fibers in ways that are not fully characterized by changes in conditional variance. For example, anchor data may shift the conditional posterior distribution of \(\tilde{\theta}\) within a fixed fiber without changing its variance. In this case, local FC equals one despite a change in the conditional posterior distribution. To distinguish these sources of posterior change, we decompose the anchor-induced posterior KL divergence into changes in the marginal distribution of the composite parameter and changes in the conditional distribution within identification fibers. We define \textbf{SPIDR} as the proportion attributable to within-fiber change, quantifying how much of the anchor-induced posterior learning distinguishes latent parameter configurations that the composite data alone cannot distinguish. In other words, SPIDR tells us what share of the learning from the additional data concerns separating the underlying components of the model.

\begin{definition}[Anchor-Induced Posterior Information]
\label{def:revised-spidr-components}
Assume $p(\btheta\mid y_{\rm cmp},y_a)\ll p(\btheta\mid y_{\rm cmp})$ (absolute continuity) and that the following KL divergences are finite. Define the total, across-fiber, and within-fiber divergences by
\begin{align}
  D_{\mathrm{total}}
  &:=\KL{p(\btheta\mid y_{\rm cmp},y_a)}{p(\btheta\mid y_{\rm cmp})},
  \nonumber\\
  D_{\mathrm{across\ fiber}}
  &:=\KL{p(\blambda\mid y_{\rm cmp},y_a)}{p(\blambda\mid y_{\rm cmp})},
  \nonumber\\
  D_{\mathrm{within\ fiber}}
  &:=\int
    \KL{p(\btheta\mid\blambda,y_{\rm cmp},y_a)}
       {p(\btheta\mid\blambda,y_{\rm cmp})}
    p(\blambda\mid y_{\rm cmp},y_a)\,d\blambda,\nonumber
  \end{align}
where $D_{\mathrm{KL}}$ denotes Kullback--Leibler divergence.

When $0<D_{\mathrm{total}}<\infty$, define
\begin{equation}
  \operatorname{SPIDR}(y_a;y_{\rm cmp})=
  \frac{D_{\mathrm{within\ fiber}}}
       {D_{\mathrm{total}}}.
  \label{eq:revised-spidr}
\end{equation}
\end{definition}

A high SPIDR, even a value of one, can accompany a small overall posterior update. Interpreting SPIDR alongside FC therefore helps assess whether predominantly within-fiber learning translates into reduced conditional variance for the scientific target.

\begin{figure}[H]
\spacingset{1}
\centering
\includegraphics[
  width=0.95\textwidth,
  height=0.5\textheight,
  keepaspectratio
]{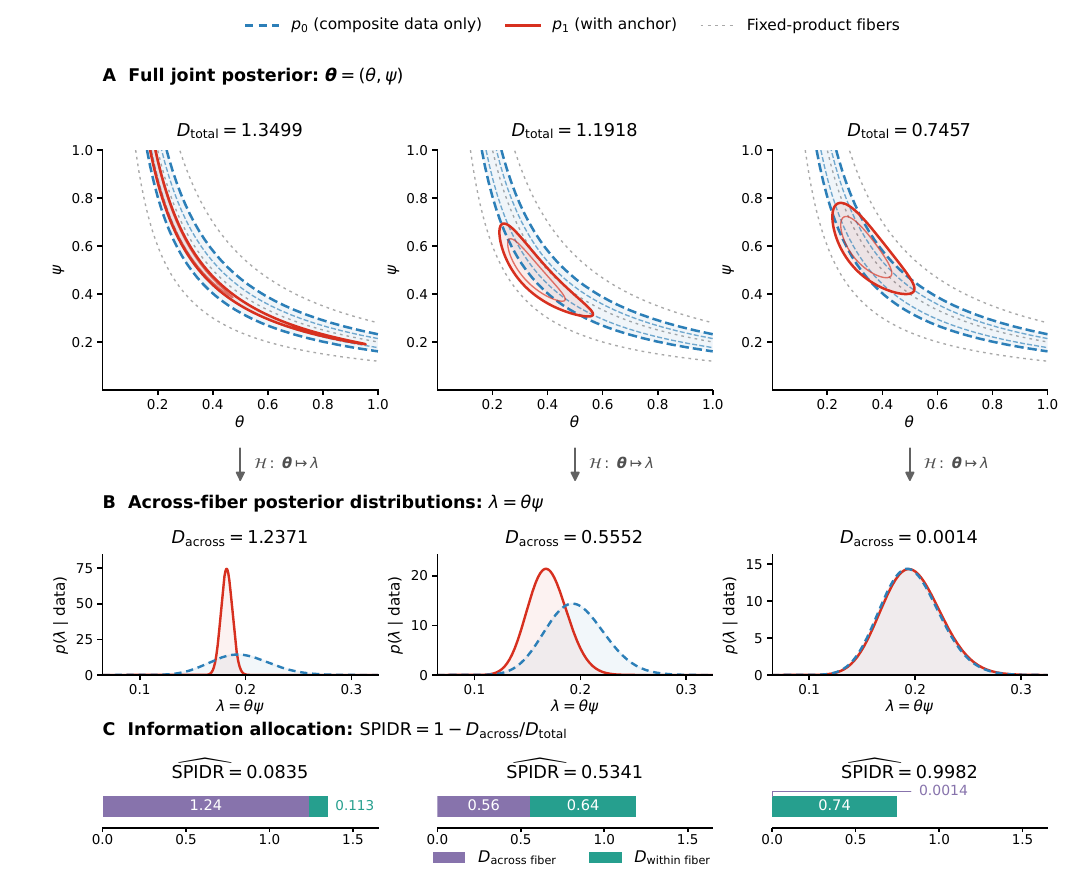}
\caption[Posterior learning across and within identification fibers.]
{Posterior learning in the product model $\lambda=\theta\psi$.
(A) Joint posterior regions before (blue dashed) and after (red)
adding anchor data; gray curves mark identification fibers.
(B) Marginal posteriors of $\lambda$.
(C) Across- and within-fiber KL contributions. All three columns use independent $\mathrm{Beta}(1,1)$ priors on $\theta$ and $\psi$ and the same baseline observation, $y_{\rm cmp}=39$ from $Y_{\rm cmp}\mid\lambda\sim\mathrm{Binomial}(200,\lambda)$. The anchor adds $M$ trials measuring the product, $B_{\rm add}\mid\lambda\sim\mathrm{Binomial}(M,\lambda)$, and $K$ trials measuring $\psi$ directly, $A_{\rm dir}\mid\psi\sim\mathrm{Binomial}(K,\psi)$. From left to right, $(M,K)=(5000,1)$, $(200,20)$, and $(1,20)$. The three datasets were selected from 35 to illustrate low, intermediate, and high SPIDR.}
\label{fig:spidr-learning}
\end{figure}

Figure~\ref{fig:spidr-learning} shows that learning a product more precisely does not necessarily reveal its individual components. In the left column, additional data mainly sharpen estimation of $\lambda=\theta\psi$, while leaving uncertainty about which values of $\theta$ and $\psi$ produce that product, i.e.,  only $8.4\%$ of posterior learning occurs within fibers (SPIDR $=0.0835$). In the right column, additional data mainly distinguish component pairs with the same product, with little change in the posterior distribution of $\lambda$, i.e., $99.8\%$ of learning occurs within fibers (SPIDR $=0.9982$). The middle column shows both types of learning, with $53.4\%$ occurring within fibers (SPIDR $=0.5341$).

\subsection{Theoretical Properties of SPIDR}
\label{sec:spidr-properties}

\begin{theorem}[Anchor-Update KL Decomposition]
\label{thm:revised-spidr-chain}
Under the conditions of Definition~\ref{def:revised-spidr-components},
\begin{equation}
  D_{\mathrm{total}}
  =D_{\mathrm{across\ fiber}}
  +D_{\mathrm{within\ fiber}},
  \label{eq:revised-spidr-chain}
\end{equation}
and, whenever $D_{\mathrm{total}}>0$,
\[
  \operatorname{SPIDR}(y_a;y_{\rm cmp})
  =1-
  \frac{D_{\mathrm{across\ fiber}}}
       {D_{\mathrm{total}}}
  \in[0,1].
\]
\end{theorem}

This is the KL chain rule applied to the measurable map $\blambda={\mathcal H}(\btheta)$.

Under the absolute-continuity conditions of Definition~\ref{def:revised-spidr-components}, $D_{\mathrm{within\ fiber}}=0$ exactly when
\[
  p(\btheta\mid\blambda,y_{\rm cmp},y_a)
  =p(\btheta\mid\blambda,y_{\rm cmp})
\]
for $p(\blambda\mid y_{\rm cmp},y_a)$-almost every $\blambda$, where equality is understood as equality of conditional distributions.

\begin{corollary}[Prospective Mutual-Information Interpretation]
\label{thm:revised-spidr-mi}
Evaluate the divergences in Definition~\ref{def:revised-spidr-components} at a future anchor dataset $Y_a$ generated under the posterior predictive law given $Y_{\rm cmp}=y_{\rm cmp}$. Whenever the expectations are finite,
\begin{align}
 \E_{Y_a\mid y_{\rm cmp}}[D_{\mathrm{total}}]
 &=I(\btheta;Y_a\mid Y_{\rm cmp}=y_{\rm cmp}),
 \label{eq:revised-spidr-mi-full}\\
 \E_{Y_a\mid y_{\rm cmp}}[D_{\mathrm{across\ fiber}}]
 &=I(\blambda;Y_a\mid Y_{\rm cmp}=y_{\rm cmp}),
 \label{eq:revised-spidr-mi-lambda}\\
 \E_{Y_a\mid y_{\rm cmp}}[D_{\mathrm{within\ fiber}}]
 &=I(\btheta;Y_a\mid\blambda,Y_{\rm cmp}=y_{\rm cmp}).
 \label{eq:revised-spidr-mi}
\end{align}
\end{corollary}

All quantities use the posterior-predictive joint law conditional on $Y_{\rm cmp}=y_{\rm cmp}$, with $\blambda={\mathcal H}(\btheta)$; $D_{\mathrm{within\ fiber}}$ already averages over $p(\blambda\mid y_{\rm cmp},Y_a)$. Here $I(\cdot;\cdot\mid\cdot)$ denotes conditional mutual information. The expected within-fiber contribution is zero if and only if
\begin{equation}
 Y_a\ind\btheta\mid(\blambda,Y_{\rm cmp}=y_{\rm cmp}),
 \label{eq:revised-spidr-conditional-independence}
\end{equation}
where $\ind$ denotes conditional independence. This contribution concerns the joint parameter state, including nuisance parameters, rather than only the scalar FC target.

\begin{theorem}[Reparameterization Invariance]
\label{thm:revised-spidr-invariance}
Let $\btheta^{*}=\mathcal{G}_{\btheta}(\btheta)$ and $\widetilde\blambda=\mathcal{G}_\lambda(\blambda)$, where $\mathcal{G}_{\btheta}$ and $\mathcal{G}_\lambda$ are measurable bijections with measurable inverses. Define the transformed composite map by $\widetilde {\mathcal H}=\mathcal{G}_\lambda\circ {\mathcal H}\circ\mathcal{G}_{\btheta}^{-1}$, so that $\widetilde\blambda=\widetilde {\mathcal H}(\btheta^{*})$.  Let tildes on the diagnostics denote their values computed in these transformed coordinates. Then each of the three KL divergences in Definition~\ref{def:revised-spidr-components}, and hence SPIDR, is unchanged when computed in the transformed coordinates.
\end{theorem}

A composite map that changes the fiber partition, rather than relabeling it bijectively, defines a different estimand.

For anchor sample size $n_{\rm anc}$, suppose the divergences remain finite and $D_{\mathrm{within\ fiber},n_{\rm anc}}>0$ with probability tending to one. If
\[
 \frac{D_{\mathrm{across\ fiber},n_{\rm anc}}}
      {D_{\mathrm{within\ fiber},n_{\rm anc}}}
 \xrightarrow{P_0}\xi_{\rm KL}\in[0,\infty),
 \qquad\text{then}\qquad
 \operatorname{SPIDR}_{n_{\rm anc}}\xrightarrow{P_0}(1+\xi_{\rm KL})^{-1}.
\]
Thus SPIDR tends to one only when $D_{\mathrm{across\ fiber},n_{\rm anc}}=o_{P_0}(D_{\mathrm{within\ fiber},n_{\rm anc}})$; the across-fiber divergence need not itself tend to zero. Proofs of the KL chain rule, mutual-information identities, reparameterization invariance, and relative-growth limit are in Appendices~\SPIDRref{app:spidr-chain}, \SPIDRref{app:spidr-mi}, \SPIDRref{app:spidr-invariance}, and~\SPIDRref{app:spidr-growth}, respectively.

\subsection{Computation of SPIDR}
\label{sec:spidr-computation}

We compute SPIDR by estimating the ratios of the anchored to composite-only posterior densities for both $\btheta$ and the composite. If an anchor introduces additional parameters, we marginalize them out of both posteriors before calculating the KL divergences. Neural classifiers provide density-ratio estimates that can be used for KL estimation \citep{mukherjee2020ccmi}. To connect posterior distributions with limited overlap, we adapt the auxiliary-distribution multiclass framework of \cite{srivastava2023estimating} to a posterior temperature path. The networks are trained on samples from intermediate power posteriors that progressively incorporate the anchor likelihood, using temperature levels as classification labels. The paired log density ratio predictions are averaged over anchored-posterior test draws to estimate the total and across-fiber KL divergences. Their difference gives the within-fiber contribution, whose ratio to the total divergence yields SPIDR. Details of the temperature-path construction and network fitting are provided in Appendix~\SPIDRref{app:spidr-computation}.

\section{Simulation Study}
\label{sec:simulation-main}
The simulation studies assess how FC and SPIDR respond to anchor sample size, composite likelihood family, prior specification, and the allocation of additional observations between composite and direct component measurements. We examine how the share and magnitude of within-fiber learning relate to target variance contraction, and assess posterior interval coverage under different priors.

\paragraph{Data Generation.}
All four settings use the product model $\lambda=\theta\psi$,
with 200 replicates per condition. In replicate $r$, we
independently generate
$\theta_r\sim\mathrm{Uniform}(0.08,0.22)$ and
$\psi_r\sim\mathrm{Uniform}(0.55,0.90)$, and set
$\lambda_r=\theta_r\psi_r$. Unless varied in a particular
setting, the observations follow $Y_{{\rm cmp},r}\mid\lambda_r
\sim\mathrm{Binomial}(200,\lambda_r),
\qquad
Y_{a,r}\mid\psi_r
\sim\mathrm{Binomial}(100,\psi_r),
$
conditionally independently given $(\theta_r,\psi_r)$.

The four settings examine different aspects of anchor-induced
learning. Setting I varies the direct-anchor sample size to
assess how increasing information about $\psi$ affects
within-fiber learning and target variance contraction.
Setting II changes the composite likelihood family to examine
whether the diagnostics behave similarly under Binomial,
Poisson, and Gaussian observation models. Setting III varies
the fitted priors to assess how prior centering and concentration
affect the diagnostics and posterior interval coverage.
Setting IV varies the allocation of a fixed number of additional
trials between measurements of $\lambda$ and direct measurements
of $\psi$, examining how this allocation changes the balance
between across- and within-fiber learning and the resulting
target variance contraction. In Setting IV, the anchor comprises $Y_a=(B_{\rm add},A_{\rm dir})$,
with
\[
B_{\rm add}\mid\lambda\sim\mathrm{Binomial}(M,\lambda),
\qquad
A_{\rm dir}\mid\psi\sim\mathrm{Binomial}(K,\psi),
\qquad M+K=1000.
\]
These counts and the composite-only observation are conditionally
independent given $(\theta,\psi)$. The direct-measurement fraction
is $\alpha=K/(M+K)$. Table~\ref{tab:simulation-main-settings} lists the conditions
for each setting.

\paragraph{Model Fitting and Diagnostic Computation.}
The baseline fit uses only $Y_{\rm cmp}$, whereas
the anchored fit uses both $Y_{\rm cmp}$ and $Y_a$. Both retain
the parameter state $\btheta=(\theta,\psi)$ and the same fitted
priors. These priors are independent $\mathrm{Beta}(1,1)$
distributions unless varied in Setting III.

Integrated FC targets $\tilde{\theta}=\psi$ and is computed by conditional
quadrature, averaging both conditional variances over the same
anchored composite distribution. SPIDR is estimated using
temperature networks evaluated on held-out posterior draws
(Appendix~\SPIDRref{sec:neural-spidr}). Empirical coverage of equal-tail
95\% posterior intervals for $\theta$, $\psi$, and $\lambda$ is
assessed in Settings I--III. Exact prior specifications and
additional computational details are provided in
Appendix~\SPIDRref{app:simulation-computation}.

\begin{table}[!htbp]
\centering
\caption{Simulation settings and conditions. Unless otherwise
specified, composite data follow $\mathrm{Binomial}(200,\lambda)$,
anchor data follow $\mathrm{Binomial}(100,\psi)$, and fitted
priors on $\theta$ and $\psi$ are independent $\mathrm{Beta}(1,1)$.}
\label{tab:simulation-main-settings}
\spacingset{1}\small
\setlength{\tabcolsep}{4pt}
\begin{tabular}{@{}
>{\raggedright\arraybackslash}p{0.08\textwidth}
>{\raggedright\arraybackslash}p{0.20\textwidth}
>{\raggedright\arraybackslash}p{0.66\textwidth}
@{}}
\toprule
Setting & Feature varied & Conditions \\
\midrule
I & Direct-anchor size
& $Y_a\mid\psi\sim\mathrm{Binomial}(K,\psi)$,
with $K\in\{0,5,25,100,500,1000\}$. \\
\addlinespace
II & Composite likelihood family
& $Y_{\rm cmp}\mid\lambda$ follows
$\mathrm{Binomial}(200,\lambda)$,
$\mathrm{Poisson}(235\lambda)$, or
$\mathrm{Normal}(\lambda,0.03^2)$;
the direct anchor has $K=100$. \\
\addlinespace
III & Prior sensitivity
& Independent fitted prior pairs: flat; near-centered
with moderate or high concentration; and miscentered
with moderate concentration. \\
\addlinespace
IV & Additional-data allocation
& $M+K=1000$, with
$\alpha=K/(M+K)\in\{0.01,0.05,0.20,0.50,1\}$;
$B_{\rm add}$ measures $\lambda$ and
$A_{\rm dir}$ measures $\psi$. \\
\bottomrule
\end{tabular}
\end{table}

\FloatBarrier
\subsection{Simulation Results}

In the following tables, FC, KL, and SPIDR are replicate means; SPIDR averages replicate-specific ratios. KL is in nats, and coverage refers to equal-tail 95\% intervals.

\paragraph{Setting I: Direct-Anchor Size.}
Table~\ref{tab:simulation-main-size} shows that increasing anchor size strengthens within-fiber learning while the information share changes little. A high SPIDR can therefore accompany very different magnitudes of learning and degrees of target contraction. The KL magnitudes and FC provide the complementary information needed to interpret the ratio; the average trends do not imply monotonicity for individual datasets.

\begin{table}[!htbp]
\centering
\caption{Setting I: direct-anchor sample size. SPIDR is undefined at $K=0$, when the baseline and anchored posteriors coincide.}
\label{tab:simulation-main-size}
\spacingset{1}\small
\setlength{\tabcolsep}{5pt}
\begin{tabular}{rrrrrr}
\toprule
$K$ & $\FCint$ & Total KL & \shortstack{Across-fiber\\KL} & \shortstack{Within-fiber\\KL} & SPIDR \\
\midrule
0 & 1.000 & 0.000 & 0.000 & 0.000 & -- \\
5 & 0.464 & 0.714 & 0.004 & 0.710 & 0.993 \\
25 & 0.120 & 1.498 & 0.004 & 1.494 & 0.997 \\
100 & 0.031 & 2.193 & 0.004 & 2.190 & 0.998 \\
500 & 0.006 & 2.987 & 0.005 & 2.983 & 0.998 \\
1000 & 0.003 & 3.319 & 0.005 & 3.313 & 0.998 \\
\bottomrule
\end{tabular}
\end{table}

\FloatBarrier
\paragraph{Setting II: Likelihood Family.}
Table~\ref{tab:simulation-main-likelihood} shows similar diagnostic behavior across the three composite observation models. Each likelihood identifies the product but leaves its decomposition unresolved, so the direct anchor primarily supplies within-fiber information.

\begin{table}[!htbp]
\centering
\caption{Setting II: comparison of likelihood families with a direct anchor of size $K=100$.}
\label{tab:simulation-main-likelihood}
\spacingset{1}\small
\setlength{\tabcolsep}{5pt}
\begin{tabular}{lrrrrr}
\toprule
Likelihood & $\FCint$ & Total KL & \shortstack{Across-fiber\\KL} & \shortstack{Within-fiber\\KL} & SPIDR \\
\midrule
Binomial & 0.031 & 2.177 & 0.004 & 2.174 & 0.998 \\
Poisson & 0.031 & 2.195 & 0.003 & 2.191 & 0.998 \\
Gaussian & 0.030 & 2.260 & 0.010 & 2.250 & 0.995 \\
\bottomrule
\end{tabular}
\end{table}

\FloatBarrier
\paragraph{Setting III: Prior Sensitivity.}
Table~\ref{tab:simulation-main-prior} illustrates how baseline uncertainty affects the apparent contribution of an anchor. Both concentration and centering influence coverage; a near-centered prior need not ensure calibration. FC and SPIDR describe the update relative to the chosen prior, so they do not replace prior sensitivity analysis. The miscentered comparison is not concentration-matched, so it does not isolate the effect of prior centering.

\begin{table}[!htbp]
\centering
\caption{Setting III: prior sensitivity with a direct anchor of size $K=100$. Exact prior pairs are given in Appendix~\SPIDRref{app:simulation-computation}.}
\label{tab:simulation-main-prior}
\spacingset{1}\small
\setlength{\tabcolsep}{5pt}
\begin{tabular}{lrrrrr}
\toprule
 & & & \multicolumn{3}{c}{Coverage} \\
\cmidrule(lr){4-6}
Prior & $\FCint$ & SPIDR & $\theta$ & $\psi$ & $\lambda$ \\
\midrule
Flat & 0.030 & 0.998 & 0.935 & 0.955 & 0.925 \\
Near-centered, moderate & 0.155 & 0.997 & 0.950 & 0.965 & 0.955 \\
Near-centered, concentrated & 0.462 & 0.981 & 0.945 & 0.785 & 0.930 \\
Miscentered, moderate & 0.171 & 0.937 & 0.770 & 0.885 & 0.845 \\
\bottomrule
\end{tabular}
\end{table}

\FloatBarrier
\paragraph{Setting IV: Additional-Data Allocation.}
Table~\ref{tab:simulation-main-allocation} shows that allocating more additional trials to direct measurement of $\psi$ increases the within-fiber share of posterior learning and strengthens conditional target precision. As $\alpha$ increases from $0.01$ to $1$, mean SPIDR rises from $0.549$ to $0.998$, while integrated FC decreases from $0.273$ to $0.003$. Across-fiber KL decreases from $0.901$ to $0.005$, whereas within-fiber KL increases from $1.039$ to $3.247$. Thus, a fixed number of added trials can produce different allocations of posterior information and different degrees of target contraction.

\begin{table}[!htbp]
\centering
\caption{Setting IV: allocation of 1,000 additional observations between composite measurements ($M$) and direct component measurements ($K$), with $\alpha=K/(M+K)$.}
\label{tab:simulation-main-allocation}
\spacingset{1}\small
\setlength{\tabcolsep}{4pt}
\begin{tabular}{rrrrrrrr}
\toprule
$\alpha$ & $M$ & $K$ & $\FCint$ & Total KL & \shortstack{Across-fiber\\KL} & \shortstack{Within-fiber\\KL} & SPIDR \\
\midrule
0.01 & 990 & 10 & 0.273 & 1.940 & 0.901 & 1.039 & 0.549 \\
0.05 & 950 & 50 & 0.061 & 2.749 & 0.881 & 1.867 & 0.701 \\
0.20 & 800 & 200 & 0.015 & 3.354 & 0.801 & 2.553 & 0.778 \\
0.50 & 500 & 500 & 0.006 & 3.602 & 0.617 & 2.985 & 0.843 \\
1.00 & 0 & 1000 & 0.003 & 3.252 & 0.005 & 3.247 & 0.998 \\
\bottomrule
\end{tabular}
\end{table}

\FloatBarrier
\section{Applications}
\label{sec:applications}

We illustrate FC and SPIDR across disease surveillance,
structural econometrics, isotope mixing, and an ODE-based
mechanistic model. Each application involves data that inform
parameter combinations without separately identifying their
components. SPIDR measures the share of learning from an
additional source that distinguishes states with the same
composite value, while FC measures changes in conditional
variance for scientific targets. The applications illustrate
how these contributions vary across models, sources, and
targets. Additional model details, priors, and computational
details are provided in
Appendix~\SPIDRref{app:applications}.

\subsection{Bayesian Measurement Error}
\label{sec:beacon}

The Bayesian Error-Adjusted Coverage and Outcome Network
(BEACON) combines 2023 gestational diabetes mellitus (GDM)
counts from the Oklahoma State Department of Health (OSDH)
and Cherokee Nation (CN) to estimate county-level prevalence
among American Indian and Alaska Native (AI/AN) women. OSDH
observations are available for 28 of Oklahoma's 77 counties,
and CN observations for 12, with 11 counties represented
in both sources.

For county $c$, let $\rho_c$ denote true GDM prevalence,
$\phi_c$ state ascertainment, and $\kappa_c$ effective CN
capture. Conditional on these probabilities, the two sources
follow independent observation models
\[
\begin{aligned}
Y_c^{\mathrm{OSDH}}&\sim\operatorname{Binomial}
   (n_c^{\mathrm{OSDH}},\rho_c\phi_c),\\
Y_c^{\mathrm{CN}}&\sim\operatorname{Binomial}
   (n_c^{\mathrm{CN}},\rho_c\kappa_c),
\end{aligned}
\]
each applied where that source is observed. The fixed
denominators are county AI/AN birth totals and refer to
overlapping populations across sources. For all counties
$c=1,\ldots,77$, the probabilities follow the regressions
\begin{align}
\operatorname{logit}(\rho_c)
 &=\beta_0+\mathbf x_c^\top\boldsymbol\beta+u_c^{(\rho)}+v_c^{(\rho)},
 \label{eq:beacon-prevalence}\\
\operatorname{logit}(\phi_c)
 &=\gamma_0+\gamma_1\log(x_c^{\rm AIAN})+u_c^{(\phi)}+v_c^{(\phi)},
 \label{eq:beacon-sensitivity}\\
\operatorname{logit}(\kappa_c)
 &=\alpha_0+\alpha_1\,\mathrm{clinics}_c+\alpha_3\,\mathrm{spillover}_c.
 \label{eq:beacon-capture}
\end{align}
Here $\mathbf x_c$ contains SNAP participation, low food access,
and adequate prenatal care; $x_c^{\rm AIAN}$ is the fixed AI/AN
population proportion. For each process $s\in\{\rho,\phi\}$,
$u_c^{(s)}$ is a spatial county effect and $v_c^{(s)}$ is an
independent, mean-zero Gaussian county effect. The spatial
fields have intrinsic conditional autoregressive (ICAR) priors
on the county adjacency graph. The predictors
$\mathrm{clinics}_c$ and $\mathrm{spillover}_c$ are the county's
Indian Health Service (IHS) facility count and the mean count in adjacent counties,
respectively. Shared coefficients and spatial dependence allow
counties without case observations to borrow information from
observed counties.

OSDH supplies the composite-only data through
$\lambda_c=\rho_c\phi_c$. At a fixed product, every pair
with $\lambda_c<\rho_c<1$ and $\phi_c=\lambda_c/\rho_c$
gives exactly the same OSDH distribution. Thus, OSDH data
alone cannot distinguish higher prevalence with lower
ascertainment from lower prevalence with higher ascertainment.
CN supplies the anchor through the second product
$\rho_c\kappa_c$. Because capture is also unknown, this
source does not directly point-identify prevalence; its
contribution depends on shared prevalence, conditional source
independence, and the capture regression.

\begin{figure}[!htbp]
\spacingset{1}
\centering
\includegraphics[width=0.80\linewidth]
{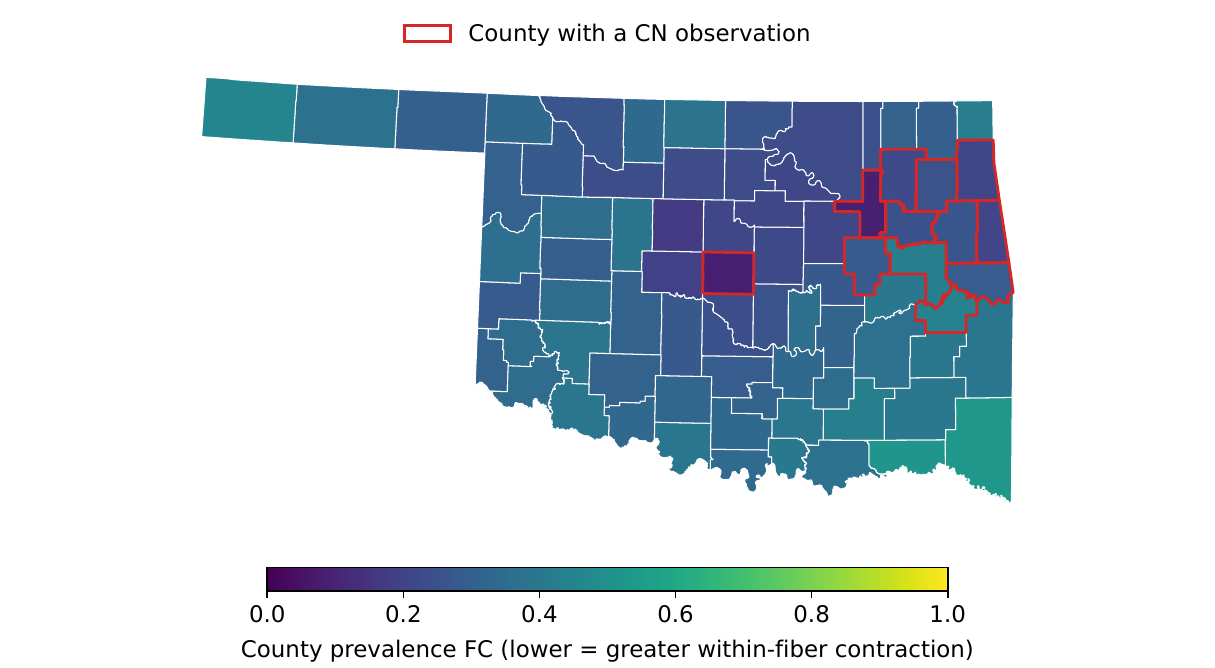}
\caption{County-level integrated FC for GDM prevalence in
Oklahoma. Lower values indicate greater within-fiber
contraction after adding CN data. Red outlines identify the
12 counties with direct CN observations.}
\label{fig:beacon-fc-map1}
\end{figure}

We define the fiber index as the full county product vector
$\blambda=(\rho_1\phi_1,\ldots,\rho_{77}\phi_{77})$ and compute
FC for each county prevalence target $\tilde{\theta}_c=\rho_c$.
Conditioning on all 77 products deliberately refines the
partition determined by the 28 observed OSDH products.
SPIDR concerns the prevalence--ascertainment parameter state
after marginalizing the CN capture coefficients.
Figure~\ref{fig:beacon-fc-map1} shows contraction throughout
the state, with median FC $0.311$ and range
$0.083$--$0.534$. The estimated total, across-fiber, and
within-fiber KL divergences are $12.8201$, $3.7342$, and
$9.0858$ nats, respectively, giving SPIDR $=0.7087$.
Thus, approximately $70.9\%$ of the posterior learning occurs
within fibers, accompanied by substantial reductions in
conditional prevalence variance.  Together, FC and SPIDR indicate that CN data help separate
underlying GDM prevalence from incomplete state ascertainment,
and that this learning translates into greater conditional
precision in county prevalence estimates.
Prior specifications and computational details are provided in
Appendix~\SPIDRref{app:beacon}.

\FloatBarrier
\subsection{Matrix Rotation Non-Identifiability}
\label{subsec:application-svar}

We analyze the four-variable monthly proxy structural vector
autoregression (SVAR) of \citet{caldara2019monetary}, using
162 months of macroeconomic observations from January 1994
to June 2007. The observed vector $y_t$ contains the federal
funds rate, log industrial production, unemployment, and log
producer prices; $x_t$ stacks twelve lags and an intercept.
The model has reduced form
\[
\begin{aligned}
y_t&=B'x_t+\varepsilon_t^{\rm RF},
&\varepsilon_t^{\rm RF}&\sim N_4(0,\Sigma),\\
B&=A_+A_0^{-1},
&\Sigma&=(A_0A_0')^{-1},
\end{aligned}
\]
where $A_0$ is the contemporaneous structural coefficient
matrix and $A_+$ collects structural lag coefficients and
the intercept. The scientific targets are entries of $A_0$;
the standardized structural shocks are
$e_t=A_0'\varepsilon_t^{\rm RF}\sim N_4(0,I_4)$.

The macroeconomic likelihood depends only on
$\blambda=(B,\Sigma)$. At fixed $(B,\Sigma)$, the parameterization
\[
A_0=C_\Sigma^{-T}O_{\rm rot},\qquad
A_+=BA_0,\qquad C_\Sigma C_\Sigma'=\Sigma,
\]
gives the same macroeconomic distribution for every orthogonal
matrix $O_{\rm rot}$, where $C_\Sigma$ is the Cholesky factor
of $\Sigma$. These rotations change the structural shock
directions without changing the observable distribution.
Additional macroeconomic observations can therefore sharpen
the reduced form without resolving the structural orientation.

A high-frequency policy proxy supplies the anchor model
\[
z_t^{\rm proxy}=b_{\rm proxy}e_{1t}+\sigma_\nu\nu_t,
\qquad \nu_t\sim N(0,1),
\]
with unknown loading $b_{\rm proxy}$, noise scale $\sigma_\nu>0$,
and noise independent of the structural shocks. For
$b_{\rm proxy}\ne0$, it can distinguish the first shock
direction up to sign, while leaving rotations among the
remaining three shocks unresolved. We impose the common sign
convention $(A_0)_{11}>0$ in both fits, compute scalar FC for
each entry of $A_0$, and calculate SPIDR for
$\btheta=(A_0,A_+)$ after marginalizing the proxy loading and
noise parameters.

\begin{figure}[!htbp]
\spacingset{1}
\centering
\includegraphics[width=0.68\linewidth]
{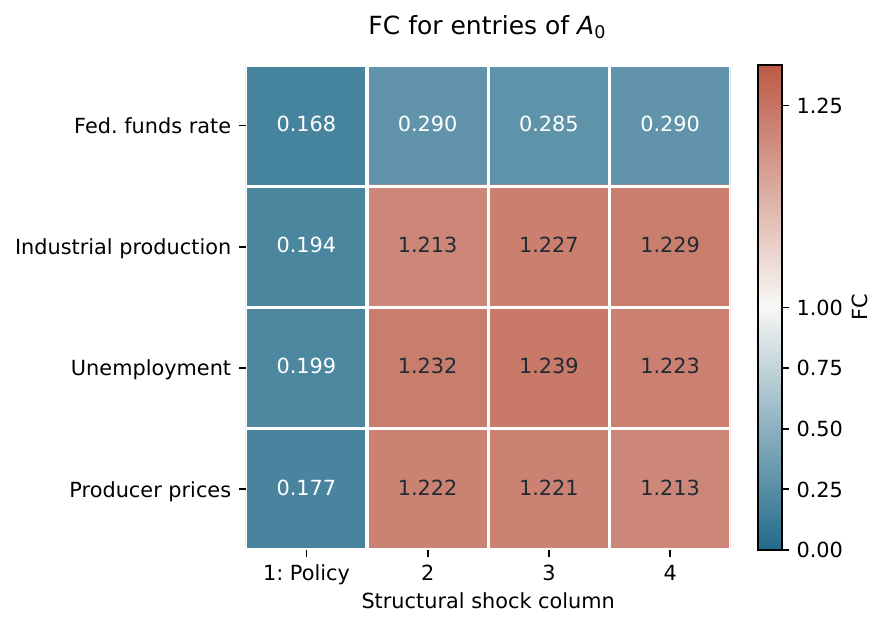}
\caption{Integrated FC for the 16 contemporaneous structural
coefficients in $A_0$. Columns index structural shocks;
the first is linked to the policy proxy. Blue indicates
contraction and red expansion relative to FC $=1$.}
\label{fig:svar-fc-matrix}
\end{figure}

Figure~\ref{fig:svar-fc-matrix} shows first-column FC values
of $0.168$--$0.199$, whereas values in the lower-right
$3\times3$ block exceed one. The estimated total,
across-fiber, and within-fiber KL divergences are
$3.2094$, $0.6283$, and $2.5812$ nats, giving
SPIDR $=0.8042$. Thus, most posterior learning distinguishes
macro-equivalent structural states, but the variance
reductions are concentrated in the proxy-linked shock.
The application illustrates why a high within-fiber learning
share need not imply improved precision for every structural
coefficient.  Together, FC and SPIDR indicate that the policy proxy helps
distinguish structural explanations that fit the macroeconomic
data equally well, substantially improving conditional precision
for coefficients associated with the policy shock. These gains
do not extend to all shocks: the remaining shock directions
retain rotational ambiguity, and some coefficients have greater
conditional variance after adding the proxy. Model and computational details are provided
in Appendix~\SPIDRref{app:svar}, including the specification based on \citet{caldara2019monetary}. 

\FloatBarrier
\subsection{Mixture Weight Non-Identifiability}
\label{subsec:application-geese}

We analyze Period 8 of the Geese dataset associated with
\citet{parnell2013bayesian}, using the corresponding
\texttt{simmr} model for 36 plasma samples. The scientific
targets are the four dietary proportions
$\boldsymbol w$, with $w_k>0$ and
$\sum_k w_k=1$. Carbon isotope measurements provide
the composite-only data, and nitrogen measurements from the
same samples provide the anchor.

For sample $i=1,\ldots,36$, isotope $j=C,N$, and food source $k=1,\ldots,4$, the model is
\[
\begin{aligned}
W_{kj}
 &=\frac{w_k\zeta_{kj}}
         {\sum_{\ell=1}^4w_\ell\zeta_{\ell j}},\\
\mu_j&=\sum_{k=1}^4W_{kj}d_{kj},\\
V_j
 &=\underbrace{\sum_{k=1}^4(W_{kj})^2
    V_{kj}}_{S_j}+\sigma_j^2,\\
y_{ij}\mid\boldsymbol w,\sigma_j
 &\sim N(\mu_j,V_j).
\end{aligned}
\]
Here $\zeta_{kj}$, $d_{kj}$, and
$V_{kj}$ are observed elemental concentrations,
corrected source means, and source/enrichment variances.
The resulting source/enrichment variance contribution is $S_j$,
and $\sigma_j$ is an unknown residual standard deviation.
Measurements are conditionally independent across samples and isotopes given $(\boldsymbol w,\sigma_C,\sigma_N)$,
and the second Normal argument is variance.

Carbon data inform only the mean and total variance
$\blambda=(\mu_C,V_C)$. The carbon variance decomposes as
\[
S_C(\boldsymbol w)=\sum_{k=1}^4 W_{kC}(\boldsymbol w)^2V_{kC},
\qquad
V_C=S_C(\boldsymbol w)+\sigma_C^2,
\]
where $S_C(\boldsymbol w)$ is the contribution from source/enrichment
variation under diet $\boldsymbol w$, and $\sigma_C^2$ is the residual
variance. Even if $\mu_C$ and $V_C$ were known exactly, the diet would
remain unidentified. Holding the carbon mean $\mu_C$ fixed requires
\[
\sum_{k=1}^4 w_k\zeta_{kC}(d_{kC}-\mu_C)=0.
\]
Together with $\sum_k w_k=1$, this leaves two directions of dietary
variation. Changes in $S_C(\boldsymbol w)$ can be compensated by changes
in $\sigma_C^2$ to keep the total variance $V_C$ fixed. Different diets
can therefore produce exactly the same $N(\mu_C,V_C)$ carbon
distribution, so more carbon samples cannot distinguish them.
Nitrogen supplies additional constraints,
but its unknown residual scale means that the second isotope
need not point-identify the diet. FC targets the four dietary
proportions, and SPIDR concerns the diet--carbon parameter
state after marginalizing the nitrogen residual scale.

For Period 8, integrated FC values are $0.9918$ for Zostera,
$0.9472$ for Grass, $0.9833$ for \emph{U. lactuca}, and
$0.9077$ for Enteromorpha. The estimated total, across-fiber,
and within-fiber KL divergences are $0.07486$, $0.07200$,
and $0.00287$ nats, giving SPIDR $=0.0383$.
The FC estimates imply reductions in the averaged within-fiber dietary variances of about $0.8\%$--$9.2\%$. The KL decomposition assigns approximately $3.8\%$ of the estimated posterior update to learning within carbon-defined fibers. The small estimated within-fiber contribution remains sensitive to numerical estimation error because the total and across-fiber KL estimates are close. Results for all eight Period groups and further details are provided in
Appendix~\SPIDRref{app:geese}, which gives the isotope-mixing specification associated with \citet{parnell2013bayesian}.

\subsection{Non-Identifiability in ODE Models}
\label{subsec:application-predator}

We use the first-instar \emph{Macrolophus pygmaeus} feeding
trials of \citet{papanikolaou2021predator} and the
Beddington--DeAngelis model implemented in \texttt{BayesFR}
Tutorial~8. In trial $i$, $Y_i$ is the observed number of eggs
consumed, $N_{0i}$ the initial egg count, and $n_i$
the predator count. The unknown attack rate $a$,
handling time $\tau$, and interference coefficient
$c$ are shared across predator densities:
\[
\begin{aligned}
Y_i\mid\btheta&\overset{\rm ind}{\sim}
   \operatorname{Binomial}(N_{0i},\pi_i),\\
a_i&=\frac{a}
   {1+c(n_i-1)},\\
a_i n_i\Delta_i
 &=-\log(1-\pi_i)
 +a_i\tau N_{0i}\pi_i.
\end{aligned}
\]
Here $a_i$ is the effective attack rate in trial $i$, and the last
equation gives the integrated ODE response for the consumption
probability $\pi_i$. Time is measured in complete
12-hour trials, so $\Delta_i=1$.
We observe $Y_i$, treat $N_{0i}$, $n_i$, and
$\Delta_i$ as known experimental inputs, and estimate
$\btheta=(a,\tau,c)$.

The composite-only data comprise 59 two-predator trials ($n_i=2$),
whose likelihood depends only on
\[
\blambda=\left(\frac{a}{1+c},\tau\right).
\]
Under this model, variation in initial prey density makes the
effective attack rate $a/(1+c)$ and handling time $\tau$
structurally identifiable from the two-predator trials.
The attack rate $a$ and interference coefficient $c$ are
not separately identifiable.
At fixed $\blambda=(\lambda_1,\lambda_2)$, every pair satisfying
$a=\lambda_1(1+c)$ gives exactly the
same distribution of consumption counts. These trials cannot
distinguish a higher attack rate with stronger interference
from a lower attack rate with weaker interference, even with
more trials at the same predator density.

The anchor comprises 79 single-predator trials ($n_i=1$), for which
$a_i=a$. Under the shared-parameter
model, changing predator density therefore provides
information that can separate attack rate from interference.
For the target $\tilde{\theta}=c$, integrated
FC is $0.0488$ and SPIDR is $0.6455$. The anchor reduces
averaged within-fiber interference variance by approximately
$95.1\%$, while $64.5\%$ of posterior learning occurs within
fibers. This application illustrates how changing an
experimental design can inform mechanistic components that
remain unresolved under a fixed design. Model and
computational details are provided in
Appendix~\SPIDRref{app:predator}.

\section{Discussion}
\label{sec:discussion}

Additional data can improve estimation of an observable
parameter combination without resolving the latent components
of scientific interest. This distinction matters when deciding
whether a new source addresses the uncertainty motivating its
collection. SPIDR quantifies the share of posterior learning
that distinguishes states with the same composite value,
while FC measures the change in conditional variance for a
specified scientific target. Together, they connect the
allocation of posterior learning to its consequences for
conditional target precision.

The simulations demonstrate why neither diagnostic is
sufficient alone. Increasing the direct-anchor sample size
produces substantial additional variance contraction even
when SPIDR remains close to one. A stable information share
can therefore accompany large differences in the strength
of learning. Allocating a fixed number of additional
measurements between the composite and a latent component
changes both the within-fiber learning share and conditional target
precision. These results show that the contribution of
additional data depends on what they measure, not simply
how many observations they provide. The prior comparisons
also show that the diagnostics describe an update relative
to a specified baseline: neither substantial contraction
nor predominantly within-fiber learning guarantees
calibrated posterior intervals.

The applications demonstrate the breadth of the framework
across biostatistics, econometrics, ecological mixing models,
and mechanistic models. Its common requirement is a composite
map through which the original likelihood depends on the
parameter state. States sharing a composite value are
indistinguishable under that observation process, whether
the ambiguity arises from multiplicative measurement error,
likelihood-preserving matrix rotations, nonunique mixture
compositions, or effective parameter combinations in a
dynamical model. This formulation allows the same diagnostic
questions to be asked across disciplines while retaining
the scientific meaning of each application's targets.

The applications also reveal distinct ways in which
additional sources contribute. Information can propagate
through a hierarchy, resolve selected structural directions,
or separate mechanistic parameters through a change in
experimental design. An additional measurement channel
can also provide little information about unresolved
components. The framework accommodates these different
outcomes without assuming that a source must resolve every
unidentified direction to be useful. The scientific contribution of an additional source depends on which ambiguities it addresses
and which targets benefit.

Conditional precision must also be distinguished from
overall precision. A source that primarily sharpens
estimation of the composite may improve marginal precision
for a scientific target even if FC remains near one.
Likewise, low SPIDR does not imply that a source is
uninformative; it indicates that most posterior learning
concerns the composite rather than its decomposition.
The diagnostics should therefore accompany marginal
posterior summaries and be interpreted in relation to
the scientific purpose of adding the source.

FC quantifies how an anchor changes target uncertainty within fibers, and SPIDR quantifies the share of the posterior update that occurs within fibers. Computing the diagnostics requires reliable draws from both the composite-only and anchored posteriors. The composite-only posterior can be harder to sample when it concentrates along a ridge that an informative anchor helps resolve. In such settings, established approaches such as transparent reparameterization can facilitate sampling by separating the composite from the coordinates that describe its latent decomposition \citep{richardson2011transparent,lee2024issues}. In several of our analyses, we used standard MCMC for both fits. Where the model structure permitted, we obtained composite-only posterior draws directly or by rejection sampling in reparameterized coordinates (Appendices~\SPIDRref{app:simulation-computation} and~\SPIDRref{app:applications}).

Computational reliability is particularly important when
the estimated contribution is small. In our implementation,
within-fiber KL is estimated by subtracting across-fiber
KL from total KL, so errors in either estimate can dominate
a small residual. FC similarly requires accurate conditional
variance estimates at fiber values supported by the anchored
posterior, where baseline samples may be sparse. Future work
should develop error assessments that account for posterior
sampling, conditional-moment estimation, and density-ratio
estimation. Small estimated departures from zero KL or from
FC equal to one require numerical validation beyond
stability across training seeds.

A further opportunity is to use the framework before
collecting additional data. The mutual-information identities provide a basis for comparing the expected contributions of proposed sources or experimental designs. Such comparisons could help determine whether resources are better spent refining an observable combination or measuring a component more directly. A practical design criterion would need to combine these expected contributions with target-specific precision, collection costs, and uncertainty about the proposed measurement process.

\section*{Declaration of Generative AI Use}
During manuscript preparation, the authors used OpenAI Codex (GPT-6) to improve the clarity and consistency of the wording and to adjust LaTeX formatting. The tool also assisted with updates to the replication code and the code used to plot the computed results in Figure~\ref{fig:spidr-learning}. The authors take full responsibility for the accuracy and integrity of the manuscript and accompanying materials.

\section*{Data and Code Availability}
The data sources and simulation settings are described in Section~\ref{sec:applications} and Appendices~\ref{app:simulation-computation} and~\ref{app:applications}. Access to third-party data is subject to the original providers' terms. The replication code is not publicly available with this preprint.

\section*{Acknowledgments}
We thank Paul Gustafson for his helpful comments and suggestions. This research was supported by the National Institutes of Health under grant R01MD020144.

\clearpage
\appendix

\section{Fiber Contraction}
\label{app:fcproofs}

\subsection[No Within-Fiber Anchor Information and Predictive Averaging]{No Within-Fiber Anchor Information and\\Predictive Averaging}
\label{app:fc-no-information}

\begin{proof}[Proof of Theorem~\SPIDRref{thm:revised-composite-only-fc}]
Write $L_{\rm anc}(\btheta)=p(y_a\mid\btheta,y_{\rm cmp})$, and let $\mu_{\blambda}$ be a common reference measure for the conditional posterior densities on $\F_{\blambda}$. For fixed $\blambda$, conditional Bayes' formula gives
\[
 p(\btheta\mid\blambda,y_{\rm cmp},y_a)=
 \frac{L_{\rm anc}(\btheta)p(\btheta\mid\blambda,y_{\rm cmp})}
 {\int_{\F_{\blambda}}L_{\rm anc}(\vartheta)
 p(\vartheta\mid\blambda,y_{\rm cmp})\,\mu_{\blambda}(d\vartheta)}.
\]
On the fiber, $L_{\rm anc}(\btheta)=p(y_a\mid\blambda,y_{\rm cmp})$ is constant and cancels, giving $p(\btheta\mid\blambda,y_{\rm cmp},y_a)=p(\btheta\mid\blambda,y_{\rm cmp})$. Hence $\Var(\tilde{\theta}\mid\blambda,y_{\rm cmp},y_a)=\Var(\tilde{\theta}\mid\blambda,y_{\rm cmp})$ and $\FCloc(\blambda;y_{\rm cmp},y_a)=1$. Averaging both variances with the same anchored marginal posterior establishes $\FCint(y_{\rm cmp},y_a)=1$.
\end{proof}

Fix a fiber indexed by $\blambda$ and let $\tilde{\theta}$ denote the scalar target value; other within-fiber coordinates are integrated out.  Define the conditional composite-posterior predictive joint density
\[
  p(\tilde{\theta},y_a\mid\blambda,y_{\rm cmp})=p(\tilde{\theta}\mid\blambda,y_{\rm cmp})p(y_a\mid \tilde{\theta},\blambda,y_{\rm cmp}).
\]
Here $y_{\rm cmp}$ is fixed. The induced predictive density is $p(y_a\mid\blambda,y_{\rm cmp})=\int p(\tilde{\theta},y_a\mid\blambda,y_{\rm cmp})\,d\tilde{\theta}$. If $\E(\tilde{\theta}^2\mid\blambda,y_{\rm cmp})<\infty$, the law of total variance gives
\[
\begin{aligned}
  \Var(\tilde{\theta}\mid\blambda,y_{\rm cmp})
  &=\int \Var(\tilde{\theta}\mid\blambda,y_{\rm cmp},y_a)p(y_a\mid\blambda,y_{\rm cmp})\,dy_a\\
  &\quad+\int
    \left\{\E(\tilde{\theta}\mid y_{\rm cmp},y_a,\blambda)
           -\E(\tilde{\theta}\mid\blambda,y_{\rm cmp})\right\}^2
    p(y_a\mid\blambda,y_{\rm cmp})\,dy_a.
\end{aligned}
\]
If also $\Var(\tilde{\theta}\mid\blambda,y_{\rm cmp})>0$, dividing by it yields $\int\FCloc(\blambda;y_{\rm cmp},y_a)p(y_a\mid\blambda,y_{\rm cmp})\,dy_a\le1$.  Equality holds exactly when $\E(\tilde{\theta}\mid y_{\rm cmp},y_a,\blambda)=\E(\tilde{\theta}\mid\blambda,y_{\rm cmp})$ for $p(y_a\mid\blambda,y_{\rm cmp})$-almost every $y_a$.  This posterior-predictive averaging statement does not impose a pointwise ordering for a realized dataset.

\subsection{Two Finite-Sample Limitations}
\label{app:fc-limitations}

The variance ratio does not establish the converse of the no-within-fiber-information theorem.  Let $\lambda=\theta\psi$ and fix a fiber value $\bar\lambda$.

\begin{example}[A Likelihood Update with Unchanged Conditional Variance]
Let the composite-only conditional posterior satisfy $\tilde{\theta}=\log\psi\mid y_{\rm cmp},\bar\lambda\sim N(0,1)$ and $\theta=\bar\lambda/\psi$.  Take composite data $Y_{\rm cmp}\mid\theta,\psi\sim N(\theta\psi,1)$ and an anchor $Y_a\mid\psi\sim N(0,\psi^{-2\delta_{\rm tilt}})$, $\delta_{\rm tilt}\ne0$.  For the realization $Y_a=0$, the anchor-data likelihood contribution on the fiber is proportional to $\psi^{\delta_{\rm tilt}}=e^{\delta_{\rm tilt}\tilde{\theta}}$. Consequently,
\[
  p(\tilde{\theta}\mid y_{\rm cmp},Y_a=0,\bar\lambda)
  \propto e^{\delta_{\rm tilt}\tilde{\theta}-\tilde{\theta}^2/2}
  \propto e^{-(\tilde{\theta}-\delta_{\rm tilt})^2/2},
\]
so the posterior is $N(\delta_{\rm tilt},1)$.  The conditional distribution changes but the variance ratio equals one.
\end{example}

\begin{example}[Finite-Sample Variance Expansion]
Let the composite-only conditional posterior satisfy $\psi\mid y_{\rm cmp},\bar\lambda\sim\operatorname{Unif}(1,2)$, $\theta=\bar\lambda/\psi$, and $x(\psi)=2\psi-3$.  Let a categorical anchor have probabilities
\[
  \Prob(Y_a=1\mid\psi)=\frac{1+x^2}{4},\quad
  \Prob(Y_a=2\mid\psi)=\frac{1+x}{4},\quad
  \Prob(Y_a=3\mid\psi)=\frac{2-x-x^2}{4}.
\]
The model is identifiable because the second probability is strictly increasing in $\psi$.  Conditional on $Y_a=1$, the posterior density on $[1,2]$ is $3\{1+(2\psi-3)^2\}/4$.  Its variance is $1/10$, whereas the composite-only conditional variance is $1/12$.  Thus $\FCloc=6/5>1$.  Clipping would erase a valid posterior update.
\end{example}

\subsection{Conditions and Proof for Integrated FC Contraction}
\label{app:fc-conditions}

Fix $y_{\rm cmp}$ and the prior. Let $\tilde{\theta}=g(\btheta)\in\mathbb R$, $\tilde{\theta}_0=g(\btheta_0)$, and
\[
 p_{n_{\rm anc}}(\blambda)=p(\blambda\mid y_{\rm cmp},Y_a^{(n_{\rm anc})}),\qquad
 D_{n_{\rm anc}}=\int \Var(\tilde{\theta}\mid\blambda,y_{\rm cmp})p_{n_{\rm anc}}(\blambda)\,d\blambda.
\]
The following conditions apply to Theorem~\SPIDRref{thm:fc-consistency}.

\paragraph{Posterior Existence and Target Concentration.} The baseline and anchored posteriors are proper, $\FCint$ is well defined, and
\begin{equation}
 \E\{|\tilde{\theta}-\tilde{\theta}_0|^2\mid y_{\rm cmp},Y_a^{(n_{\rm anc})}\}
 \xrightarrow{P_0}0.
 \label{eq:fc-target-mean-square}
\end{equation}

\paragraph{Nondegenerate Integrated Baseline.} There exists a fixed $d_0>0$ such that
\begin{equation}
 P_0(D_{n_{\rm anc}}\ge d_0)\longrightarrow1.
 \label{eq:fc-positive-baseline}
\end{equation}
Both numerator and denominator use the same anchored marginal $p_{n_{\rm anc}}(\blambda)$; this condition does not require $\blambda$ to concentrate at a point.

For a bounded target $\tilde{\theta}$, condition~\eqref{eq:fc-target-mean-square} follows from ordinary posterior consistency: $\Pr(|\tilde{\theta}-\tilde{\theta}_0|>\epsilon\mid y_{\rm cmp},Y_a^{(n_{\rm anc})})\to0$ in $P_0$-probability for every $\epsilon>0$. For an unbounded target, posterior consistency alone does not imply the required mean-square convergence.

\begin{proof}[Proof of Theorem~\SPIDRref{thm:fc-consistency}]
The conditional law of total variance gives
\[
 \int \Var(\tilde{\theta}\mid\blambda,y_{\rm cmp},Y_a^{(n_{\rm anc})})p_{n_{\rm anc}}(\blambda)\,d\blambda
 \le \Var(\tilde{\theta}\mid y_{\rm cmp},Y_a^{(n_{\rm anc})})
 \le \E\{|\tilde{\theta}-\tilde{\theta}_0|^2\mid y_{\rm cmp},Y_a^{(n_{\rm anc})}\}.
\]
The final term converges to zero by \eqref{eq:fc-target-mean-square}. Dividing by $D_{n_{\rm anc}}$ and using \eqref{eq:fc-positive-baseline} proves \SPIDReqref{eq:fc-integrated-limit}. If $|\tilde{\theta}-\tilde{\theta}_0|\le B_{\tilde{\theta}}$ on the support, then, for every $\epsilon>0$,
\[
 \E\{|\tilde{\theta}-\tilde{\theta}_0|^2\mid y_{\rm cmp},Y_a^{(n_{\rm anc})}\}
 \le \epsilon^2+
 B_{\tilde{\theta}}^2\Pr(|\tilde{\theta}-\tilde{\theta}_0|>\epsilon\mid y_{\rm cmp},Y_a^{(n_{\rm anc})}).
\]
Posterior consistency and then $\epsilon\downarrow0$ give the claimed mean-square convergence.
\end{proof}

\subsection{Exponential-Family Special Case}
\label{app:grouped-exp-proof}

Let $\zeta_{\rm anc}(\btheta)$ be the anchor's natural-parameter vector, a known function of the unknown state $\btheta$ whose dimension stays fixed as $n_{\rm anc}$ grows, and let $\zeta_{{\rm anc},0}=\zeta_{\rm anc}(\btheta_0)$ be its true value. It need not determine every coordinate of $\btheta$ and is not an additional free parameter. Suppose the anchor likelihood has the form
\[
 L_{{\rm anc},n_{\rm anc}}(\btheta)
 =c_{n_{\rm anc}}^{\rm base}(Y_a^{(n_{\rm anc})})\exp\!\left[
 \zeta_{\rm anc}(\btheta)^\top T_{n_{\rm anc}}^{\rm suff}-\mathcal A_{n_{\rm anc}}\{\zeta_{\rm anc}(\btheta)\}\right],
\]
where $T_{n_{\rm anc}}^{\rm suff}=T_{n_{\rm anc}}^{\rm suff}(Y_a^{(n_{\rm anc})})$ is the observed sufficient-statistic vector, $\mathcal A_{n_{\rm anc}}$ is the known log-partition function that normalizes the exponential family, and $c_{n_{\rm anc}}^{\rm base}$ is its parameter-free carrier factor. These functions are specified by the sampling model, not separately estimated. This includes a single exponential family ($G_{\rm anc}=1$) and products of a fixed number $G_{\rm anc}$ of group-specific families, with $G_{\rm anc}$ denoting the number of groups. Standard finite-dimensional posterior consistency results supply concentration of $\zeta_{\rm anc}$ under their sampling, regularity and prior-support conditions. With $y_{\rm cmp}$ fixed, the relevant prior for this update is the distribution of $\zeta_{\rm anc}(\btheta)$ induced by $p(\btheta\mid y_{\rm cmp})$.

\begin{corollary}[Bounded Targets of Consistent Anchor Parameters]
\label{cor:exp-fc}
Suppose that, for every $\delta>0$,
\[
 \Pr\{\|\zeta_{\rm anc}(\btheta)-\zeta_{{\rm anc},0}\|>\delta\mid y_{\rm cmp},Y_a^{(n_{\rm anc})}\}
 \xrightarrow{P_0}0.
\]
If $\tilde{\theta}=g_{\rm exp}\{\zeta_{\rm anc}(\btheta)\}$ is bounded, $g_{\rm exp}$ is continuous at $\zeta_{{\rm anc},0}$, and the posterior-existence and denominator conditions of Theorem~\SPIDRref{thm:fc-consistency} hold, then $\FCint\xrightarrow{P_0}0$.
\end{corollary}
Here $g_{\rm exp}$ is a prespecified function of the natural parameter. Continuity gives posterior consistency of $\tilde{\theta}$ at $\tilde{\theta}_0=g_{\rm exp}(\zeta_{{\rm anc},0})$; boundedness gives mean-square convergence, so Theorem~\SPIDRref{thm:fc-consistency} applies. In the simulation, the observed anchor count $Y_a\mid\psi\sim\operatorname{Binomial}(K,\psi)$, with known trial total $K$ and unknown success probability $\psi$, is the simplest $G_{\rm anc}=1$ case: $\zeta_{\rm anc}=\operatorname{logit}(\psi)$ and $\tilde{\theta}=\psi=\operatorname{logit}^{-1}(\zeta_{\rm anc})$ as $K\to\infty$.

Corollary~\ref{cor:exp-fc} applies when the anchor posterior concentrates at $\zeta_{{\rm anc},0}$. For a bounded target $\tilde{\theta}=g_{\rm exp}\{\zeta_{\rm anc}(\btheta)\}$ with $g_{\rm exp}$ continuous at $\zeta_{{\rm anc},0}$, this gives the mean-square convergence required by Theorem~\SPIDRref{thm:fc-consistency}. The consistency condition is stated explicitly in the corollary. It must hold for the actual anchor sampling design and the induced composite-only distribution of $\zeta_{\rm anc}$, which serves as the prior for the anchor update. Correct specification, regularity and prior support must therefore be checked on that scale. In a grouped design, sufficient information must accumulate for each component of $\zeta_{\rm anc}$. An exponential-family likelihood representation alone is not a consistency guarantee.

For the scalar Binomial simulation, $\psi_0\in(0,1)$ and the induced baseline assigns positive probability to every neighborhood of $\psi_0$. Standard Binomial posterior consistency gives concentration of $\zeta_{\rm anc}=\operatorname{logit}(\psi)$ as $K\to\infty$. The inverse logit is continuous and $0<\psi<1$, so the bounded-target argument in Appendix~\ref{app:fc-conditions} supplies mean-square convergence. The nondegenerate integrated baseline remains a separate condition for the FC conclusion. No independence or conjugacy of the model parameters is required by this implication.

\subsection{Computation of FC}
\label{app:fc-computation}

The neural estimators for FC and SPIDR use $K_{\rm CV}$-fold cross-validation. Posterior draws are grouped by whole chain or sampling ancestry, keeping temperature paths with their initialization chains; contiguous chain blocks may also define FC folds. Each fold serves in turn as the test set, while the remaining draws are divided into training and validation sets. Preprocessing and network weights use training draws only; validation loss selects checkpoints. Rotating through all folds supplies test predictions for every anchored draw, which are pooled for averaging. Predictions from three training seeds are averaged to reduce variation due to random initialization. Application-specific folds and fixed training configurations are specified below.

Conditional variances for FC can be computed analytically or by quadrature when the conditional posterior is tractable, and by conditional-moment regression from joint posterior samples otherwise. Let $\widehat V_0^{\rm FC}(\blambda)$ and $\widehat V_1^{\rm FC}(\blambda)$ estimate $\Var(\tilde{\theta}\mid\blambda,y_{\rm cmp})$ and $\Var(\tilde{\theta}\mid\blambda,y_{\rm cmp},y_a)$, respectively. For anchored-posterior evaluation fibers $\blambda^{({i})}\sim p(\blambda\mid y_{\rm cmp},y_a)$, ${i}=1,\ldots,N_{\mathrm{MC}}$,
\begin{equation}
 \widehat\FCint
 =\frac{\sum_{{i}=1}^{N_{\mathrm{MC}}}\widehat V_1^{\rm FC}(\blambda^{({i})})}
        {\sum_{{i}=1}^{N_{\mathrm{MC}}}\widehat V_0^{\rm FC}(\blambda^{({i})})}.
 \label{eq:revised-fc-estimator}
\end{equation}
Here hats denote numerical estimates and $N_{\mathrm{MC}}$ is a posterior draw count. For neural estimation, evaluate both variance functions at the same anchored test draws and take the ratio of their averages across all folds.

\subsubsection{Neural Conditional-Moment Estimation}
\label{app:neural-fc}

Let $k=0$ index the composite-only posterior and $k=1$ the anchored posterior, with observed datasets $\mathcal D_0=y_{\rm cmp}$ and $\mathcal D_1=(y_{\rm cmp},y_a)$. For each posterior $k$, a paired sample $(\blambda,\tilde{\theta})$ from $p(\blambda,\tilde{\theta}\mid\mathcal D_k)$ supplies a regression observation without evaluating a conditional density. Values from different retained iterations must not be mixed. The first-stage population target under squared-error loss is
\[
 M_k^{\rm FC}(\blambda)=\arg\min_{\tilde{\theta}_*}\E\{(\tilde{\theta}-\tilde{\theta}_*)^2\mid\blambda,\mathcal D_k\}=\E(\tilde{\theta}\mid\blambda,\mathcal D_k).
\]
If $M_k^{\rm FC}$ were known, the second-stage population target would be
\[
 V_k^{\rm FC}(\blambda)=\E[\{\tilde{\theta}-M_k^{\rm FC}(\blambda)\}^2\mid\blambda,\mathcal D_k]=\Var(\tilde{\theta}\mid\blambda,\mathcal D_k).
\]
Here $M_k^{\rm FC}$ and $V_k^{\rm FC}$ are the posterior conditional mean and variance functions, not additional scientific model parameters. The implemented estimator replaces $M_k^{\rm FC}$ by its fitted first-stage network and regresses the resulting squared residuals on $\blambda$. This is a two-stage conditional-moment estimator, not a Gaussian likelihood or a conditional density model, and it permits skewed or multimodal conditional distributions.

\paragraph{Architecture and Fitting.} Fit separate two-stage pipelines under the composite-only and anchored posteriors. For a single scalar target, each stage has one output; multiple scalar targets may share hidden layers with target-specific heads. The mean stage minimizes a scaled squared-error loss for $\tilde{\theta}$. The variance stage minimizes scaled squared error against the squared residuals from the selected, frozen mean network. Weight decay, minibatch training, and gradient clipping are applied separately in the two stages.

\paragraph{Support-Constrained Outputs.} For known conditional support $\underline{\tilde{\theta}}(\blambda)\le \tilde{\theta}\le \overline{\tilde{\theta}}(\blambda)$, use
\begin{align}
 \widehat M_k^{\rm FC}&=\underline{\tilde{\theta}}+(\overline{\tilde{\theta}}-\underline{\tilde{\theta}})\operatorname{sigmoid}(\alpha_k^{\rm mean}),\\
 \widehat V_k^{\rm FC}&=(\widehat M_k^{\rm FC}-\underline{\tilde{\theta}})(\overline{\tilde{\theta}}-\widehat M_k^{\rm FC})\operatorname{sigmoid}(\alpha_k^{\rm var}),\\
 \widehat M_{2,k}^{\rm FC}&=\bigl(\widehat M_k^{\rm FC}\bigr)^2+\widehat V_k^{\rm FC},
 \label{eq:neural-bounded-moments}
\end{align}
where $\alpha_k^{\rm mean}$ and $\alpha_k^{\rm var}$ are unconstrained scalar outputs of the fitted mean and variance networks, and $\operatorname{sigmoid}(x)=(1+e^{-x})^{-1}$. The functions $\underline{\tilde{\theta}}(\blambda)$ and $\overline{\tilde{\theta}}(\blambda)$ are known conditional support bounds. The derived output $\widehat M_{2,k}^{\rm FC}$ estimates the conditional second moment $\E(\tilde{\theta}^2\mid\blambda,\mathcal D_k)$. These are diagnostic regression outputs rather than additional parameters of the observation model. These constraints encode a support-based variance bound and do not specify a conditional distribution. Boundary moments are approached as limits.

For a one-sided or unbounded target, possible mean activations are
\[
 \begin{aligned}
 \widehat M_k^{\rm FC}(\blambda)&=
 \begin{cases}
  \operatorname{softplus}(\alpha_k^{\rm mean}), & \tilde{\theta}\in(0,\infty),\\
  \underline{\tilde{\theta}}+\operatorname{softplus}(\alpha_k^{\rm mean}), & \tilde{\theta}\in(\underline{\tilde{\theta}},\infty),\\
  \overline{\tilde{\theta}}-\operatorname{softplus}(\alpha_k^{\rm mean}), & \tilde{\theta}\in(-\infty,\overline{\tilde{\theta}}),\\
  \alpha_k^{\rm mean}, & \tilde{\theta}\in\mathbb R,
 \end{cases}\\[4pt]
 \widehat V_k^{\rm FC}&=\operatorname{softplus}(\alpha_k^{\rm var}),\\[4pt]
 \widehat M_{2,k}^{\rm FC}&=\bigl(\widehat M_k^{\rm FC}\bigr)^2+\widehat V_k^{\rm FC}.
 \end{aligned}
\]
Softplus is evaluated numerically as $\max(x,0)+\log(1+e^{-|x|})$.

\begin{jasaalgorithm}
\caption{Two-Stage Neural Computation of Fiber Contraction}
\label{alg:compute-fc}
\begin{algorithmic}[1]
\Require Paired draws $(\blambda_k^{(s)},\tilde{\theta}_k^{(s)})$ from $p(\blambda,\tilde{\theta}\mid y_{\rm cmp})$ for $k=0$ and $p(\blambda,\tilde{\theta}\mid y_{\rm cmp},y_a)$ for $k=1$, with chain and iteration identifiers.
\State Use the training, validation, and test splits described above for each posterior.
\For{each test fold $b_{\rm fold}$}
  \For{$k=0,1$}
    \State Learn input standardization and target scaling from the training draws only.
    \State Fit a mean network with response $\tilde{\theta}_k$ and select its epoch using validation scaled squared error.
    \State Freeze the selected mean network and compute squared-residual responses $\{\tilde{\theta}_k-\widehat M_k^{\rm FC}(\blambda_k)\}^2$ on the training and validation draws.
    \State Fit a variance network on the training squared residuals and select its epoch using validation scaled squared error.
  \EndFor
  \State At every anchored fiber draw $\blambda_1^{(i)}$ in test fold $b_{\rm fold}$, predict $\widehat V_1^{{\rm FC},(-b_{\rm fold})}(\blambda_1^{(i)})$ with the anchored pipeline and $\widehat V_0^{{\rm FC},(-b_{\rm fold})}(\blambda_1^{(i)})$ with the composite-only pipeline.
\EndFor
\State Pool the paired variance predictions from all test folds.
\State If both averages are finite and the baseline average is positive, compute $\widehat\FCint=\sum_i \widehat V_1^{{\rm FC},(-b_{\rm fold}(i))}(\blambda_1^{(i)})/\sum_i \widehat V_0^{{\rm FC},(-b_{\rm fold}(i))}(\blambda_1^{(i)})$.
\State Report both averaged conditional variances and integrated FC when defined.
\Ensure Averaged conditional-variance estimates and integrated FC when defined.
\end{algorithmic}
\end{jasaalgorithm}

\clearpage
\section{Source-Partitioned Information Decomposition for Recoverability}
\label{app:spidrproofs}

\subsection{KL Chain Rule}
\label{app:spidr-chain}

Conditional distributions on identification fibers are understood as regular conditional distributions. Let $\mu_{\blambda}$ denote the reference measure on $\F_{\blambda}$ associated with the chosen fiber coordinates, so that $p(\btheta\mid\blambda)$ denotes a density with respect to $\mu_{\blambda}$. Marginal densities on $\Lambda$ use a common reference measure, denoted by $d\blambda$.

\begin{proof}[Proof of Theorem~\SPIDRref{thm:revised-spidr-chain}]
Disintegration gives the following density-ratio identity for $p(\btheta\mid y_{\rm cmp},y_a)$-almost every $\btheta$:
\[
\begin{aligned}
 \frac{p(\btheta\mid y_{\rm cmp},y_a)}{p(\btheta\mid y_{\rm cmp})}
 &=\frac{p(\blambda\mid y_{\rm cmp},y_a)}{p(\blambda\mid y_{\rm cmp})}\\
 &\quad\times
 \frac{p(\btheta\mid\blambda,y_{\rm cmp},y_a)}
      {p(\btheta\mid\blambda,y_{\rm cmp})},
 \qquad \blambda=\mathcal H(\btheta).
\end{aligned}
\]
Both conditional densities use the same fiber reference measure $\mu_{\blambda}$. In smooth coordinates, any common Jacobian cancels in the ratio; no factorization of the ambient density into a marginal density and a fiber density is required. Taking logarithms and integrating under $p(\btheta\mid y_{\rm cmp},y_a)$ gives
\begin{align*}
D_{\mathrm{total}}
&=\int p(\btheta\mid y_{\rm cmp},y_a)
 \log\frac{p(\blambda\mid y_{\rm cmp},y_a)}{p(\blambda\mid y_{\rm cmp})}\,d\btheta\\
&\quad+\int p(\btheta\mid y_{\rm cmp},y_a)
 \log\frac{p(\btheta\mid\blambda,y_{\rm cmp},y_a)}
          {p(\btheta\mid\blambda,y_{\rm cmp})}\,d\btheta.
\end{align*}
The first term integrates to $D_{\mathrm{across\ fiber}}$. Integrating the second first within each fiber and then against $p(\blambda\mid y_{\rm cmp},y_a)$ gives $D_{\mathrm{within\ fiber}}$.  Nonnegativity of both KL terms gives the bounds, and division by the positive total KL divergence gives the ratio identity.  Moreover, the within-fiber integral is zero if and only if its conditional KL integrand is zero for $p(\blambda\mid y_{\rm cmp},y_a)$-almost every $\blambda$, which is equivalent to $p(\btheta\mid\blambda,y_{\rm cmp},y_a)=p(\btheta\mid\blambda,y_{\rm cmp})$, $\mu_{\blambda}$-almost everywhere on those fibers.
\end{proof}

\subsection{Prospective Mutual-Information Interpretation}
\label{app:spidr-mi}

\begin{proof}[Proof of Corollary~\SPIDRref{thm:revised-spidr-mi}]
For fixed $y_{\rm cmp}$, the posterior predictive identity
\[
 p(\btheta,Y_a\mid y_{\rm cmp})
 =p(\btheta\mid y_{\rm cmp},Y_a)p(Y_a\mid y_{\rm cmp})
\]
and the definition of mutual information give the expected total divergence. Applying the same identity to $\blambda=\mathcal H(\btheta)$ gives the expected marginal divergence. Conditional on $\blambda$, the corresponding identity gives
\[
 I(\btheta;Y_a\mid\blambda,y_{\rm cmp})
 =\E_{Y_a\mid y_{\rm cmp}}
  \int\KL{p(\btheta\mid y_{\rm cmp},Y_a,\blambda)}
           {p(\btheta\mid y_{\rm cmp},\blambda)}
       p(\blambda\mid y_{\rm cmp},Y_a)\,d\blambda.
\]
This establishes the expected within-fiber divergence without requiring a scalar fiber parameterization. The mutual-information chain rule applies because $\blambda$ is a deterministic function of $\btheta$. Zero conditional mutual information is equivalent to $Y_a\ind\btheta\mid(\blambda,y_{\rm cmp})$.
\end{proof}

\subsection{Reparameterization Invariance}
\label{app:spidr-invariance}

\begin{proof}[Proof of Theorem~\SPIDRref{thm:revised-spidr-invariance}]
First consider densities $q(x),p(x)$ and a differentiable change of coordinates $w_{\rm tr}=\mathcal{G}(x)$ with differentiable inverse.  Define the Jacobian factor $j_{\mathcal{G}}(w_{\rm tr})=|\det D\mathcal{G}^{-1}(w_{\rm tr})|$.  The transformed densities are
\[
 \widetilde q(w_{\rm tr})=q\{\mathcal{G}^{-1}(w_{\rm tr})\}j_{\mathcal{G}}(w_{\rm tr}),
 \qquad
 \widetilde p(w_{\rm tr})=p\{\mathcal{G}^{-1}(w_{\rm tr})\}j_{\mathcal{G}}(w_{\rm tr}).
\]
The common Jacobian cancels in their ratio.  Substituting $x=\mathcal{G}^{-1}(w_{\rm tr})$ therefore gives
\[
\begin{aligned}
 \KL{\widetilde q}{\widetilde p}
 &=\int q\{\mathcal{G}^{-1}(w_{\rm tr})\}j_{\mathcal{G}}(w_{\rm tr})
       \log\frac{q\{\mathcal{G}^{-1}(w_{\rm tr})\}}{p\{\mathcal{G}^{-1}(w_{\rm tr})\}}\,dw_{\rm tr}\\
 &=\int q(x)\log\frac{q(x)}{p(x)}\,dx
 =\KL{q}{p}.
\end{aligned}
\]
For the general measurable bijections in the theorem, let
$\mathcal{Q}$ and $\mathcal{P}$ be probability measures on the
original coordinate space, corresponding to the distributions
with densities $q$ and $p$ above when such densities exist.
Assume $\mathcal{Q}\ll\mathcal{P}$, meaning that $\mathcal{Q}$ is absolutely continuous with respect to $\mathcal{P}$: for every measurable set $A$, $\mathcal{P}(A)=0$ implies $\mathcal{Q}(A)=0$. Let
$d_{\rm RN}=d\mathcal{Q}/d\mathcal{P}$ denote the Radon--Nikodym
derivative of $\mathcal{Q}$ with respect to $\mathcal{P}$.
Write
$\widetilde{\mathcal{Q}}=\mathcal{Q}\circ\mathcal{G}^{-1}$ and
$\widetilde{\mathcal{P}}=\mathcal{P}\circ\mathcal{G}^{-1}$
for the transformed probability measures.
Then, for $\widetilde{\mathcal{P}}$-almost every $w_{\rm tr}$,
\[
 \frac{d\widetilde{\mathcal{Q}}}
      {d\widetilde{\mathcal{P}}}(w_{\rm tr})
 =d_{\rm RN}\{\mathcal{G}^{-1}(w_{\rm tr})\}.
\]
Consequently,
\[
\begin{aligned}
 \KL{\widetilde{\mathcal{Q}}}{\widetilde{\mathcal{P}}}
 &=\int\log d_{\rm RN}\{\mathcal{G}^{-1}(w_{\rm tr})\}
       \,d\widetilde{\mathcal{Q}}(w_{\rm tr})\\
 &=\int\log d_{\rm RN}(x)\,d\mathcal{Q}(x)
 =\KL{\mathcal{Q}}{\mathcal{P}}.
\end{aligned}
\]

Consider the transformed posteriors $p(\btheta^{*}\mid y_{\rm cmp},y_a)$ and $p(\btheta^{*}\mid y_{\rm cmp})$. Applying the identity to $\mathcal{G}_{\btheta}$ and $\mathcal{G}_\lambda$ gives
\[
\begin{aligned}
 \widetilde D_{\mathrm{total}}
   &=D_{\mathrm{total}},\\
 \widetilde D_{\mathrm{across\ fiber}}
   &=D_{\mathrm{across\ fiber}}.
\end{aligned}
\]
The KL chain rule \SPIDReqref{eq:revised-spidr-chain} therefore gives
\[
\begin{aligned}
 &\widetilde D_{\mathrm{within\ fiber}}\\
 &\quad=\widetilde D_{\mathrm{total}}
       -\widetilde D_{\mathrm{across\ fiber}}\\
 &\quad=D_{\mathrm{total}}
       -D_{\mathrm{across\ fiber}}\\
 &\quad=D_{\mathrm{within\ fiber}}.
\end{aligned}
\]
Consequently, whenever the ratio is defined,
\[
 \widetilde{\operatorname{SPIDR}}
 =\frac{\widetilde D_{\mathrm{within\ fiber}}}
        {\widetilde D_{\mathrm{total}}}
 =\operatorname{SPIDR}.\qedhere
\]
\end{proof}

\subsection{Relative-Growth Limit}
\label{app:spidr-growth}

Under the positivity and KL-ratio convergence conditions in Section~\SPIDRref{sec:spidr-revised}, the KL chain rule gives
\[
 \operatorname{SPIDR}_{n_{\rm anc}}
 =\left(1+
 \frac{D_{\mathrm{across\ fiber},n_{\rm anc}}}
      {D_{\mathrm{within\ fiber},n_{\rm anc}}}
 \right)^{-1}
 \xrightarrow{P_0}(1+\xi_{\rm KL})^{-1}
\]
by the continuous mapping theorem.  If the ratio diverges in $P_0$-probability, SPIDR converges to zero in $P_0$-probability.  Thus increasing anchor size alone does not force SPIDR to one.

\subsection{Computation of SPIDR}
\label{app:spidr-computation}

For SPIDR, write $L_{\rm anc}(\btheta)=p(y_a\mid\btheta,y_{\rm cmp})$ for the anchor likelihood after integrating any anchor-only parameters, and $C_{\rm anc}(\blambda)=\E_{p(\btheta\mid\blambda,y_{\rm cmp})}[L_{\rm anc}(\btheta)]=p(y_a\mid\blambda,y_{\rm cmp})$ for its conditional normalizer, assuming $0<p(y_a\mid y_{\rm cmp})<\infty$. The normalizer must be retained in within-fiber likelihood ratios. Algorithm~\ref{alg:compute-spidr} summarizes the neural procedure and an alternative based on analytical, quadrature, or conditional Monte Carlo evaluation of $C_{\rm anc}$.

\subsubsection{Neural Computation of SPIDR}
\label{sec:neural-spidr}

Let $p_0$ and $p_1$ denote the normalized composite-only and anchored posterior densities on the parameter state $\btheta$, and let $p_0^\lambda,p_1^\lambda$ be their joint composite densities. Neural computation estimates two log density ratios,
\begin{equation}
\mathcal R_{\btheta}(\btheta)=\log\frac{p_1(\btheta)}{p_0(\btheta)},
\qquad
\mathcal R_\lambda(\blambda)=\log\frac{p_1^\lambda(\blambda)}{p_0^\lambda(\blambda)}.
\label{eq:nn-spidr-ratios}
\end{equation}
Both ratios use temperature-class networks fitted to actual intermediate posterior samples. The across-fiber network estimates one joint ratio for $\blambda={\mathcal H}(\btheta)$, rather than a sum of coordinatewise ratios.

\paragraph{Total-KL Ratio Estimation.}
Intermediate distributions connect posterior endpoints that a classifier may otherwise separate almost perfectly. When an anchor introduces parameters $\eta$, let $\widetilde p_0(\btheta,\eta)$ be the composite-only posterior in the unchanged augmented model. Let $\mathcal{T}\in[0,1]$ be the temperature parameter. Choose $0={\mathcal{T}}_0<\cdots<{\mathcal{T}}_{J_{\rm temp}}=1$ and sample the actual power-posterior targets
\begin{equation}
\widetilde p_{\mathcal{T}}(\btheta,\eta)
\propto\widetilde p_0(\btheta,\eta)
       p(y_a\mid\btheta,\eta,y_{\rm cmp})^{\mathcal{T}}.
\label{eq:nn-spidr-power-path}
\end{equation}
If the anchor introduces additional parameters, form the temperature-NN input from the $\btheta$ coordinates of each full-model draw, excluding the added coordinates. The resulting marginal path is
\[
\begin{aligned}
M_{\mathcal{T}}(\btheta)
 &=\E_{\widetilde p_0(\eta\mid\btheta)}
   \{p(y_a\mid\btheta,\eta,y_{\rm cmp})^{\mathcal{T}}\},\\[4pt]
p_{\mathcal{T}}^{\btheta}(\btheta)
 &=\frac{p_0(\btheta)M_{\mathcal{T}}(\btheta)}
         {\E_{p_0}\{M_{\mathcal{T}}(\btheta)\}}.
\end{aligned}
\]
In general $M_{\mathcal{T}}(\btheta)\ne M_1(\btheta)^{\mathcal{T}}$, so the logits allow nonlinear temperature dependence. Inputs may also be statistics $s=S_{\rm NN}(\btheta)$ that preserve every temperature-class density ratio. Let $p_{\mathcal{T}}^{S}$ denote the density of this statistic induced by $p_{\mathcal{T}}^{\btheta}$.

For the total-KL network, use flexible logits and class probabilities
\begin{equation}
G_j^{\btheta}(s)=\sum_{k=1}^{K_{\rm spl}} B_k({\mathcal{T}}_j)F_{\omega_{\rm NN},k}(s)+d_j^{\rm cls},
\qquad
\pi_{\omega_{\rm NN}}^{\rm cls}(j\mid s)
=\frac{e^{G_j^{\btheta}(s)}}{\sum_{k=0}^{J_{\rm temp}}e^{G_k^{\btheta}(s)}}.
\label{eq:nn-spidr-temperature-logits}
\end{equation}
Here $K_{\rm spl}$ is the number of cubic-spline basis functions $B_k$ on ${\mathcal{T}}^{1/3}$, centered so that $B_k(0)=0$; $\omega_{\rm NN}$ collects the network parameters, $F_{\omega_{\rm NN},k}$ are neural functions, and $d_j^{\rm cls}$ are class intercepts with $d_0^{\rm cls}=0$. If $s_{jr}$, $r=1,\ldots,n_j$, are training inputs from class $j$, minimize balanced multiclass cross-entropy,
\[
\mathcal L({\omega_{\rm NN}},{\boldsymbol d^{\rm cls}})
=-\frac{1}{{J_{\rm temp}}+1}\sum_{j=0}^{J_{\rm temp}}
\frac{1}{n_j}\sum_{r=1}^{n_j}
\log\pi_{\omega_{\rm NN}}^{\rm cls}(j\mid s_{jr}).
\]
At a well-specified population optimum, equal class weights give
$G_j^{\btheta,*}(s)-G_0^{\btheta,*}(s)=\log\{p_{{\mathcal{T}}_j}^{S}(s)/p_0^{S}(s)\}$.
The endpoint log-ratio estimate, including the class-intercept difference, is
\begin{equation}
\widehat{\mathcal R}_{\btheta}(\btheta)
=G_{J_{\rm temp}}^{\btheta}\{S_{\rm NN}(\btheta)\}
 -G_0^{\btheta}\{S_{\rm NN}(\btheta)\}.
\label{eq:nn-spidr-endpoint-ratio}
\end{equation}
When no anchor-only parameter is present, $M_{\mathcal{T}}(\btheta)=L_{\rm anc}(\btheta)^{\mathcal{T}}$ and the shared-potential form $G_j^{\btheta}(s)={\mathcal{T}}_jF_{\omega_{\rm NN}}^{\rm pot}(s)+d_j^{\rm cls}$ is valid whenever $s$ retains the anchor likelihood. This special case is used for the simulations and predator application. In both forms, endpoint intercept differences must be retained. Training uses temperature labels and sample features, without likelihood or known KL values as regression targets.

\paragraph{Across-Fiber Ratio Estimation.}
Marginalizing the power path gives
\begin{equation}
p_{\mathcal{T}}^\lambda(\blambda)
=p_0^\lambda(\blambda)
 \frac{\E_{p_0}\{M_{\mathcal{T}}(\btheta)\mid\blambda\}}
      {\E_{p_0}\{M_{\mathcal{T}}(\btheta)\}}.
\label{eq:nn-spidr-marginal-path}
\end{equation}
The conditional expectation generally does not have a log that is linear in ${\mathcal{T}}$. We therefore project every sampled temperature state to $\blambda={\mathcal H}(\btheta)$ and fit a second balanced multiclass network with logits $G_j^\lambda(\blambda)$ that permit nonlinear temperature dependence. At a well-specified population optimum,
\[
G_j^{\lambda,*}(\blambda)-G_0^{\lambda,*}(\blambda)
=\log\frac{p_{{\mathcal{T}}_j}^\lambda(\blambda)}{p_0^\lambda(\blambda)},
\qquad
\widehat{\mathcal R}_\lambda(\blambda)=G_{J_{\rm temp}}^\lambda(\blambda)-G_0^\lambda(\blambda).
\]
The composite network uses the same spline form as \eqref{eq:nn-spidr-temperature-logits}, with the joint composite as input and separate class intercepts. Any input reduction must preserve every temperature-class density ratio. For the total-KL network when $\eta$ is present, and for the composite network, freeze the validation-selected neural functions and refit only the class intercepts by balanced cross-entropy on training pools.

For each anchored test draw $\btheta_s\sim p_1$, let $U_s^{\rm KL}=\widehat{\mathcal R}_{\btheta}(\btheta_s)$ and $V_s^{\rm KL}=\widehat{\mathcal R}_\lambda\{{\mathcal H}(\btheta_s)\}$ be the paired log-ratio predictions. Average each draw's scores over three training seeds to reduce variation due to random initialization, then pool the averaged scores across folds, giving $n_{\rm eval}$ test draws and the estimates
\begin{equation}
\begin{aligned}
\widehat D_{\rm total}&=\frac1{n_{\rm eval}}\sum_s U_s^{\rm KL},
&\widehat D_{\rm across\ fiber}&=\frac1{n_{\rm eval}}\sum_s V_s^{\rm KL},\\
\widehat D_{\rm within\ fiber}&=\frac1{n_{\rm eval}}\sum_s(U_s^{\rm KL}-V_s^{\rm KL}),
&\widehat{\operatorname{SPIDR}}&=
\frac{\sum_s(U_s^{\rm KL}-V_s^{\rm KL})}{\sum_s U_s^{\rm KL}}.
\end{aligned}
\label{eq:nn-spidr-paired-estimator}
\end{equation}
The ratio is reported only for a finite, positive estimated total divergence above the stated numerical threshold.

\begin{jasaalgorithm}
\caption{Posterior Computation of SPIDR}
\label{alg:compute-spidr}
\begin{algorithmic}[1]
\Require Composite-posterior draws $\btheta^{C,(s)}$, $s=1,\ldots,N_C$; anchored-posterior draws $\btheta^{A,(i)}$, $i=1,\ldots,N_A$; composite map $\mathcal H$; the full augmented model for power-path sampling, and the marginal anchor likelihood $L_{\rm anc}$ when numerical integration is used.
\State $N_C,N_A$ are numerical draw counts, not observed-data sample sizes.
\If{using neural density-ratio estimation}
  \State Generate actual power-path draws in the full fitted model; discard any anchor-only coordinates to obtain $\btheta$ samples, and project these to the joint composite input. Retain chain or ancestry-group labels.
  \State Use the training, validation, and test splits described above.
  \For{each test fold}
    \State Fit both temperature classifiers with their specified architectures, using training and validation draws outside the test fold.
    \State Retain endpoint intercept differences; refit marginal class intercepts using training draws only.
    \State On the same anchored test draws, evaluate $U_i^{\rm KL}=\widehat{\mathcal R}_{\btheta}(\btheta^{A,(i)})$ and $V_i^{\rm KL}=\widehat{\mathcal R}_\lambda\{\mathcal H(\btheta^{A,(i)})\}$; average the log-ratio predictions over three training seeds within each row.
  \EndFor
  \State Pool the paired log-ratio scores from all test folds.
\Else
  \State Estimate $C_{\rm anc}(\blambda)=\E_{p(\btheta\mid\blambda,y_{\rm cmp})}[L_{\rm anc}(\btheta)]$ analytically, by numerical integration, or by conditional Monte Carlo. All SPIDR results in the applications and simulation study use the neural route above.
  \State Using $\blambda_C^{(s)}=\mathcal H(\btheta^{C,(s)})$, estimate $\log\widehat p(y_a\mid y_{\rm cmp})=\log\{N_C^{-1}\sum_s C_{\rm anc}(\blambda_C^{(s)})\}$ with stable log-mean-exp arithmetic; retain all normalizing terms.
  \State For each anchored draw, calculate the normalized log-ratio scores:
  \Statex \hspace{\algorithmicindent}$U_i^{\rm KL}=\log L_{\rm anc}(\btheta^{A,(i)})-\log\widehat p(y_a\mid y_{\rm cmp})$,
  \Statex \hspace{\algorithmicindent}$V_i^{\rm KL}=\log C_{\rm anc}\{\mathcal H(\btheta^{A,(i)})\}-\log\widehat p(y_a\mid y_{\rm cmp})$.
\EndIf
\State From all anchored rows, compute $\widehat D_{\rm total}=N_A^{-1}\sum_i U_i^{\rm KL}$, $\widehat D_{\rm across\ fiber}=N_A^{-1}\sum_i V_i^{\rm KL}$, and $\widehat D_{\rm within\ fiber}=N_A^{-1}\sum_i (U_i^{\rm KL}-V_i^{\rm KL})$.
\If{$\widehat D_{\rm total}$ is finite and greater than $10^{-10}$}
  \State Report $\widehat{\operatorname{SPIDR}}=\widehat D_{\rm within\ fiber}/\widehat D_{\rm total}$.
\Else
  \State Report SPIDR as undefined.
\EndIf
\State Report the total, across-fiber, and within-fiber KL estimates.
\Ensure Total, across-fiber and within-fiber KL estimates, and SPIDR when defined.
\end{algorithmic}
\end{jasaalgorithm}

\clearpage
\section{Scalar-Model Simulation Settings and Computation}
\label{app:simulation-computation}

The four settings in Section~\SPIDRref{sec:simulation-main} contain 18 conditions with 200 replicates per condition, giving 3,600 analyses. Settings I--III contain 2,600 analyses and Setting IV contains 1,000. The 200 analyses with $K=0$ in Setting I have identical baseline and anchored posteriors; the remaining 3,400 analyses incorporate a nonzero anchor.

\paragraph{Simulation Settings.}
In every setting, generating values satisfy $\theta_r\sim\mathrm{Uniform}(0.08,0.22)$, $\psi_r\sim\mathrm{Uniform}(0.55,0.90)$, and $\lambda_r=\theta_r\psi_r$. The common configuration uses $Y_{{\rm cmp},r}\mid\lambda_r\sim\mathrm{Binomial}(200,\lambda_r)$, $Y_{a,r}\mid\psi_r\sim\mathrm{Binomial}(100,\psi_r)$, and independent $\mathrm{Beta}(1,1)$ fitted priors. Setting I varies the direct-anchor size over $K\in\{0,5,25,100,500,1000\}$. Setting II compares $\mathrm{Binomial}(200,\lambda)$, $\mathrm{Poisson}(235\lambda)$, and $\mathrm{Normal}(\lambda,0.03^2)$ composite observations, retaining the direct anchor with $K=100$. Setting III changes the prior pairs listed below. Each replicate has one latent decomposition, with the same state $\btheta=(\theta,\psi)$, composite map $\lambda=\theta\psi$, and target $\tilde{\theta}=\psi$ in both posteriors.

Setting IV retains the common baseline and priors but adds two counts, $B_{\rm add}\mid\lambda\sim\mathrm{Binomial}(M,\lambda)$ and $A_{\rm dir}\mid\psi\sim\mathrm{Binomial}(K,\psi)$, with $M+K=1000$. The five values $\alpha\in\{0.01,0.05,0.20,0.50,1\}$ correspond, respectively, to
\[
 (M,K)\in\{(990,10),(950,50),(800,200),(500,500),(0,1000)\}.
\]
Writing the observed counts as $(b,a)$, the additional-data likelihood is
\[
 L_{{\rm anc},\mathrm{IV}}(\lambda,\psi)
 \propto\lambda^b(1-\lambda)^{M-b}\psi^a(1-\psi)^{K-a}.
\]
Both counts belong to the anchor update; the baseline contains only the original $Y_{\rm cmp}$. Within each replicate, the generating components and baseline observation are fixed across the five allocations. Independent Bernoulli sequences for composite and direct measurements provide nested prefixes of lengths $M$ and $K$. This pairs the allocation comparisons while keeping the two observation processes conditionally independent.

\paragraph{Prior Specifications.}
The independent fitted prior pairs for Setting III are
\begin{align*}
 \text{flat: }&\quad \theta,\psi\sim\mathrm{Beta}(1,1),\\
 \text{near-centered, moderate: }&\quad \theta\sim\mathrm{Beta}(3,17),\quad
                         \psi\sim\mathrm{Beta}(12,4),\\
 \text{near-centered, concentrated: }&\quad \theta\sim\mathrm{Beta}(15,85),\quad
                             \psi\sim\mathrm{Beta}(60,20),\\
 \text{miscentered, moderate: }&\quad \theta\sim\mathrm{Beta}(8,12),\quad
                             \psi\sim\mathrm{Beta}(4,4).
\end{align*}
Flat refers to a constant density on the probability scale. The near-centered pairs share means but differ in concentration; the miscentered comparison is not concentration-matched. Settings I, II, and IV use the flat pair. Prior conditions in Setting III retain their unpaired observations.

\paragraph{Posterior and Temperature Samples.}
For Settings I--III, each baseline and anchored posterior is sampled with four NIMBLE chains, using 2,000 warmup iterations and 4,000 retained iterations per chain without thinning. Equal-tail 95\% intervals from these draws assess coverage for $\theta$, $\psi$, and $\lambda$. Each nonzero-anchor analysis also uses four temperature paths with 512 retained draws at each of 73 targets after 500 warmup updates per target. The temperature levels are $\mathcal{T}_j=(j/72)^3$, $j=0,\ldots,72$, and only the anchor likelihood is raised to $\mathcal{T}_j$.

For Setting IV, exact independent rejection sampling supplies both endpoint and temperature samples. Four independent groups contain 4,000 draws per endpoint and 512 draws at each of the same 73 temperature levels. Under the flat priors, writing $y=y_{\rm cmp}$ for the observed composite-only count, the power posterior in fiber coordinates is
\[
\begin{aligned}
 p_{\mathcal{T}}(\lambda,\psi)
 &\propto\lambda^{y+\mathcal{T} b}(1-\lambda)^{N-y+\mathcal{T}(M-b)}\\
 &\quad\times\psi^{\mathcal{T} a-1}(1-\psi)^{\mathcal{T}(K-a)}
 \mathbf{1}\{0<\lambda<\psi<1\},
 \qquad N=200.
\end{aligned}
\]
The factor $\psi^{-1}$ is the Jacobian of $\theta=\lambda/\psi$. These independent draws target the same posteriors used to define FC and SPIDR.

\paragraph{Conditional Quadrature for FC.}
For fixed $\lambda$, all four settings have conditional baseline density proportional to
\[
 w_{{\rm base},\lambda}(\psi)=p(\theta=\lambda/\psi)p(\psi)/\psi,
 \qquad \lambda<\psi<1,
\]
where $p(\theta=\lambda/\psi)$ is the fitted prior density evaluated at $\lambda/\psi$. The anchored conditional density is proportional to $L_{\rm anc}(\lambda,\psi)w_{{\rm base},\lambda}(\psi)$. In Settings I--III, midpoint quadrature gives weighted conditional means and centered second moments, and 500 selected anchored-posterior draws provide the common outer weights for both variance functions.

In Setting IV, midpoint quadrature evaluates the fiber-conditional moments. Both conditional variance functions are averaged over the same 500 selected anchored-posterior draws of $\lambda$, with 125 draws from each of four independent posterior groups; integrated FC is the ratio of these averages. The additional composite likelihood is constant within each fiber, so its effect on integrated FC enters through the anchored marginal distribution of $\lambda$.

\paragraph{Neural KL Estimation.}
All four settings use the two-component temperature-network procedure in Appendix~\ref{sec:neural-spidr}. In Settings I--III, the total-KL network receives $\operatorname{logit}\psi$, which retains the complete anchor likelihood, and the across-fiber network receives $\operatorname{logit}\lambda$. Four ancestry-preserving folds provide paired scores on held-out anchored rows. In Setting IV, the total-KL network receives $(\operatorname{logit}\lambda,\operatorname{logit}\psi)$ to retain both added likelihood contributions; the across-fiber input remains $\operatorname{logit}\lambda$. Four group-based folds are used, with the same held-out anchored rows for both KL components. Within each replicate, predictions from three training seeds are averaged to reduce variation due to random initialization.

Network fits use AdamW, a cosine learning-rate schedule from $3\times10^{-4}$ to $3\times10^{-6}$, weight decay $10^{-4}$, and up to 120 epochs, with at least 60 epochs and 25 epochs of validation patience. A nominal batch of 512 contains seven observations from each of the 73 temperature classes, giving 511 observations per update. Checkpoints are selected within each fold by validation cross-entropy. Marginal class intercepts are recalibrated using training draws only. Within each replicate, the KL components and SPIDR are computed by \eqref{eq:nn-spidr-paired-estimator}. All reported nonzero-anchor KL and SPIDR results use this neural procedure. At $K=0$ in Setting I, the posteriors coincide, so all KL components are zero and SPIDR is undefined by construction. Table entries then average replicate-specific FC and KL estimates, while SPIDR averages the replicate-specific ratios; this averaging across independent replicates is distinct from pooling folds within a replicate.

\clearpage
\section{Application Models and Computational Details}
\label{app:applications}

This appendix supplements the models in Section~\SPIDRref{sec:applications} with additional data conventions, hierarchical specifications, priors, and computational details. Both posterior fits use the same augmented parameterization and priors. FC uses the conditional-moment networks in Appendix~\ref{app:neural-fc}, averaging both conditional variances over the anchored composite distribution. SPIDR uses the temperature networks in Appendix~\ref{sec:neural-spidr} after marginalizing parameters introduced only by the anchor.

Neural estimates in the applications average predictions from three training seeds to reduce variation due to random initialization. Each whole chain serves once as the test fold, with temperature paths grouped by their initialization chains. The two log-ratio predictions are paired on the same anchored rows, averaged over seeds within each row, and pooled across folds before forming the KL ratio. For the first three applications, the total-KL networks use nonlinear temperature logits, with cubic-spline functions of $\mathcal{T}^{1/3}$ and hidden widths $(128,128,64)$. Checkpoints use validation cross-entropy; their neural functions are then frozen for training-only intercept calibration.

For BEACON, the proxy SVAR, and isotope mixing, the statistics specified below preserve every temperature-class density ratio after marginalizing the independent anchor-only parameters.

\subsection{Bayesian Measurement Error}
\label{app:beacon}
\label{app:beacon-computation}

\paragraph{Data Conventions.}
The observation and regression models are specified in
Section~\SPIDRref{sec:beacon}. The included OSDH counts total 366 against
3,549 births, and the CN counts total 183 against 1,989 births.
The source denominators are not added; the CN denominator is not a
separately enumerated clinical birth cohort. Suppressed or missing
counts are not treated as zeros. Effective CN capture combines
population coverage and record capture relative to the county birth
denominator; individual linkage of CN cases to these births has not
been established. The observation model has no explicit false-positive
terms.

The parameter state $\btheta$ contains the prevalence and ascertainment regression coefficients, their county effects, and four scales. The CN model introduces $\eta=(\alpha_0,\alpha_1,\alpha_3)$; the county capture probabilities are deterministic functions of these three coefficients and fixed covariates.

\paragraph{Priors and Spatial Specification.}
For each process $s\in\{\rho,\phi\}$, the ICAR field has scale $\sigma_{u,s}$ and a sum-to-zero constraint; the independent county effects satisfy $v_c^{(s)}\sim N(0,\sigma_{v,s}^2)$. The predictor $\mathrm{clinics}_c$ counts locations in the Indian Health Service (IHS) facility list whose coordinates fall within county $c$, rather than all medical facilities or exclusively CN facilities. With $\mathcal N(c)$ denoting adjacent Oklahoma counties,
\[
\mathrm{spillover}_c=\frac{1}{|\mathcal N(c)|}
\sum_{j\in\mathcal N(c)}\mathrm{clinics}_j.
\]
This unweighted mean excludes county $c$ and out-of-state counties; both facility predictors enter on their original count scales. The independent regression priors are
\begin{gather*}
\beta_0\sim N(-2,1),\qquad
\beta_j\sim N(0.5,25)\quad(j=1,2,3),\qquad
\gamma_j\sim N(0,1)\quad(j=0,1),\\
\alpha_0\sim N(0.5,25),\qquad
\alpha_1,\alpha_3\sim N(0,1),
\end{gather*}
where the second Normal argument is the variance. Each of the four random-effect scales has a $N(0,2.5^2)$ prior truncated below at $10^{-4}$.

\paragraph{Computational Details.}
Posterior and power-posterior samples are obtained with Stan's
no-U-turn sampler (NUTS), using five chains for each endpoint fit.
County FC averages both conditional-variance estimates over the
same anchored composite draws.

The BEACON implementation uses all 77 product coordinates as predictors, two fully connected ReLU hidden layers of widths 64 and 32, and 77 target-specific outputs in each stage. For BEACON, the full product vector is fixed in the fiber, so $\underline{\tilde{\theta}}(\blambda)=\lambda_c$ and $\overline{\tilde{\theta}}(\blambda)=1$ for every county prevalence target.

For total KL, the ratio-sufficient input is the twelve $\operatorname{logit}(\rho_c)$ values at the CN counties. The total-KL network uses 512 updates per epoch; the composite network uses logit-product inputs.

\subsection{Matrix Rotation Non-Identifiability}
\label{app:svar}
\label{app:svar-computation}

For the model in Section~\SPIDRref{subsec:application-svar}, the four
components of $y_t\in\mathbb R^4$ are the last-week effective federal
funds rate, log manufacturing industrial production, unemployment, and
log final-goods producer price index. The regressor
$x_t=(y_{t-1}',\ldots,y_{t-12}',1)'\in\mathbb R^{49}$ stacks the lagged
observations and an intercept; primes denote transposes. The nonsingular
$4\times4$ matrix $A_0$ describes contemporaneous structural relations,
and the $49\times4$ matrix $A_+$ stacks twelve lag matrices and an
intercept. Write
$O_{\rm rot}=[\boldsymbol o^{(1)},\ldots,\boldsymbol o^{(4)}]$ and let
$C_\Sigma$ be the lower-triangular Cholesky factor with positive diagonal.

\paragraph{Prior Specification.}
The 48 presample months, January 1990--December 1993, supply fixed sample means $\bar y_{i,\rm pre}$ and sample standard deviations $s_i$; write $\bar{\mathbf y}_{\rm pre}=(\bar y_{1,\rm pre},\ldots,\bar y_{4,\rm pre})^\top$ and $D_{\rm pre}=\operatorname{diag}(s_1,\ldots,s_4)$.
With fixed prior mean $M_0=\begin{pmatrix}I_4\\0_{45\times4}\end{pmatrix}\in\mathbb R^{49\times4}$, both fits use
\begin{equation}
\operatorname{vec}(B)\mid\Sigma\sim
N_{196}\!\left(\operatorname{vec}(M_0),\Sigma\otimes V_B\right),
\qquad \Sigma\sim\operatorname{IW}_4(8,D_{\rm pre}^2).
\label{eq:application-svar-reduced-prior}
\end{equation}
The operator $\operatorname{vec}$ stacks columns, $\otimes$ is the Kronecker product, and the inverse-Wishart prior has eight degrees of freedom and scale $D_{\rm pre}^2$. With $D_{\rm mean}=\operatorname{diag}(\bar y_{1,\rm pre},\ldots,\bar y_{4,\rm pre})$, the fixed $49\times49$ row covariance $V_B$ is defined by
\begin{equation}
\begin{aligned}
V_B^{-1}&=\operatorname{blockdiag}\!\left(
\tfrac{1^2}{4}D_{\rm pre}^2,\tfrac{2^2}{4}D_{\rm pre}^2,\ldots,\tfrac{12^2}{4}D_{\rm pre}^2,0\right)\\
&\quad+\mathbf h_{\rm pr}\mathbf h_{\rm pr}'+\mathbf J_{\rm pr}'\mathbf J_{\rm pr},\\
\mathbf h_{\rm pr}&=\tfrac12(\bar{\mathbf y}_{\rm pre}',\ldots,\bar{\mathbf y}_{\rm pre}',1)'\in\mathbb R^{49},\\
\mathbf J_{\rm pr}&=\tfrac12[D_{\rm mean},\ldots,D_{\rm mean},0_{4\times1}]\in\mathbb R^{4\times49}.
\end{aligned}
\label{eq:application-svar-prior-covariance}
\end{equation}
The blocks $\bar{\mathbf y}_{\rm pre}'$ and $D_{\rm mean}$ repeat 12 times. The prior centers own first-lag coefficients at one and all others at zero; the squared lag-index weights strengthen shrinkage at higher lags, while $\mathbf h_{\rm pr}\mathbf h_{\rm pr}'$ and $\mathbf J_{\rm pr}'\mathbf J_{\rm pr}$ couple coefficients across lags.

Independently of $(B,\Sigma)$, draw mutually independent
\begin{equation}
\widetilde O_{\rm rot}\sim\operatorname{Haar}\{O(4)\},\qquad
\widetilde b_{\rm proxy}\sim N(0,0.1^2),\qquad
\sigma_\nu^2\sim\operatorname{IG}(1,0.0004).
\label{eq:application-svar-orthogonal-prior}
\end{equation}
The Haar prior is uniform over orthogonal orientations, and the inverse-Gamma prior uses shape 1 and scale 0.0004. To impose $(A_0)_{11}>0$, set
\begin{equation}
d_s=\operatorname{sign}\!\left\{(C_\Sigma^{-T}\widetilde O_{\rm rot})_{11}\right\},\qquad
O_{\rm rot}=\widetilde O_{\rm rot}\operatorname{diag}(d_s,1,1,1),\qquad
b_{\rm proxy}=d_s\widetilde b_{\rm proxy}.
\label{eq:application-svar-sign-convention}
\end{equation}
Simultaneously flipping the first shock direction and its loading preserves $b_{\rm proxy} e_{1t}$ and the proxy likelihood, folding the orientation prior onto the $\Sigma$-dependent sign region.

\paragraph{Computational Details.}
The composite-only posterior is sampled directly, whereas the anchored
and positive-temperature posteriors use Metropolis-within-Gibbs sampling.
We use four chains for each endpoint fit.

For SPIDR, we retain $(B,\Sigma,\boldsymbol q)$, where
$\boldsymbol q=\boldsymbol o^{(1)}$; this state preserves the KL
for the full structural parameters $(A_0,A_+)$.
Write $U$ for the matrix whose rows are the whitened residuals $(C_\Sigma^{-1}\varepsilon_t^{\rm RF})'$ and $\mathbf z^{\rm proxy}$ for the observed proxy vector. Marginalizing the independent loading and noise priors leaves a total-ratio input
\[
T(\btheta)=\left(\log\{\boldsymbol q'U'U\boldsymbol q\},\;\boldsymbol q'U'\mathbf z^{\rm proxy}\right),
\]
which contains no $b_{\rm proxy}$ or $\sigma_\nu$. The total-KL network uses 64 updates per epoch. For the composite network, the whitened residual Gram matrix and its cross-product with the proxy give the exact 14-dimensional input: the isotropic prior on the loading times the shock direction preserves this reduction at every temperature. The simultaneous sign convention leaves that product unchanged.

\subsection{Mixture Weight Non-Identifiability}
\label{app:geese}
\label{app:geese-computation}

The observation model and its nonidentifiability are described in
Section~\SPIDRref{subsec:application-geese}. The observed isotope measurements
are $y_{iC}=\delta^{13}C_i$ and $y_{iN}=\delta^{15}N_i$.
Food indices $k=1,\ldots,4$ denote Zostera, Grass, \emph{U. lactuca},
and Enteromorpha, respectively. The fixed corrected source means and
variances are precomputed from source and trophic enrichment factor
summaries. For computation, the parameter state is
$\btheta=(\boldsymbol w,\sigma_C)$, with four free coordinates,
and the anchor-only parameter is $\eta=\sigma_N$.
The residual scales satisfy $\sigma_C,\sigma_N>0.001$.

\paragraph{Prior Specification.}
The implemented \texttt{simmr} priors are
\begin{equation}
\begin{aligned}
\xi_k&\overset{\rm iid}{\sim}N(0,1),\qquad
w_k=\frac{\exp(\xi_k)}{\sum_{\ell=1}^4\exp(\xi_\ell)},\quad k=1,\ldots,4,\\
\sigma_j&=0.001+r_j,\qquad
r_j\sim\operatorname{Gamma}(3,\mathrm{rate}=0.06),\quad j=C,N.
\end{aligned}
\label{eq:application-geese-priors}
\end{equation}
The Gaussian log-weights $\xi_k$ define the prior on the three-dimensional dietary simplex through the softmax; the residual offsets $r_C,r_N$ are independent of each other and of $\boldsymbol w$.

\paragraph{Computational Details.}
For each Period, we sample both posteriors using four chains with
independence Metropolis--Hastings and slice sampling. The same sampler
supplies draws at the 73 anchor powers
$\mathcal{T}_j=(j/72)^3$, $j=0,\ldots,72$.
Temperature paths retain their initialization-chain identities for
cross-validation.
For FC, the four dietary proportions are the responses and
$(\mu_C,\log V_C)$ is the regression input.
The composite-only and anchored conditional-variance functions are both evaluated
on held-out anchored composite draws; the ratio of their pooled averages estimates integrated FC.
The two-stage networks have hidden widths $(64,32)$.
For total KL, we use the ratio-sufficient input
\[
T(\btheta)=\left(\mu_N(\boldsymbol w),\,
                   \log S_N(\boldsymbol w)\right),
\]
which preserves the posterior density ratio after marginalizing the independent
anchor-only scale $\sigma_N$.
The across-fiber network uses $(\mu_C,\log V_C)$.
Both temperature networks have hidden widths $(128,128,64)$ and use cubic-spline
functions of $\mathcal{T}^{1/3}$, 64 updates per epoch, and training-only intercept calibration.
Four whole-chain folds supply paired held-out total and across-fiber log-ratio predictions.
For all eight Period groups, paired log-ratio predictions are averaged over three training seeds and held-out anchored draws to estimate the total and across-fiber KL divergences. Their difference gives within-fiber KL, whose ratio to the total KL estimate gives SPIDR.

\begin{figure}[htbp]
\spacingset{1}
\centering
\includegraphics[width=\linewidth]{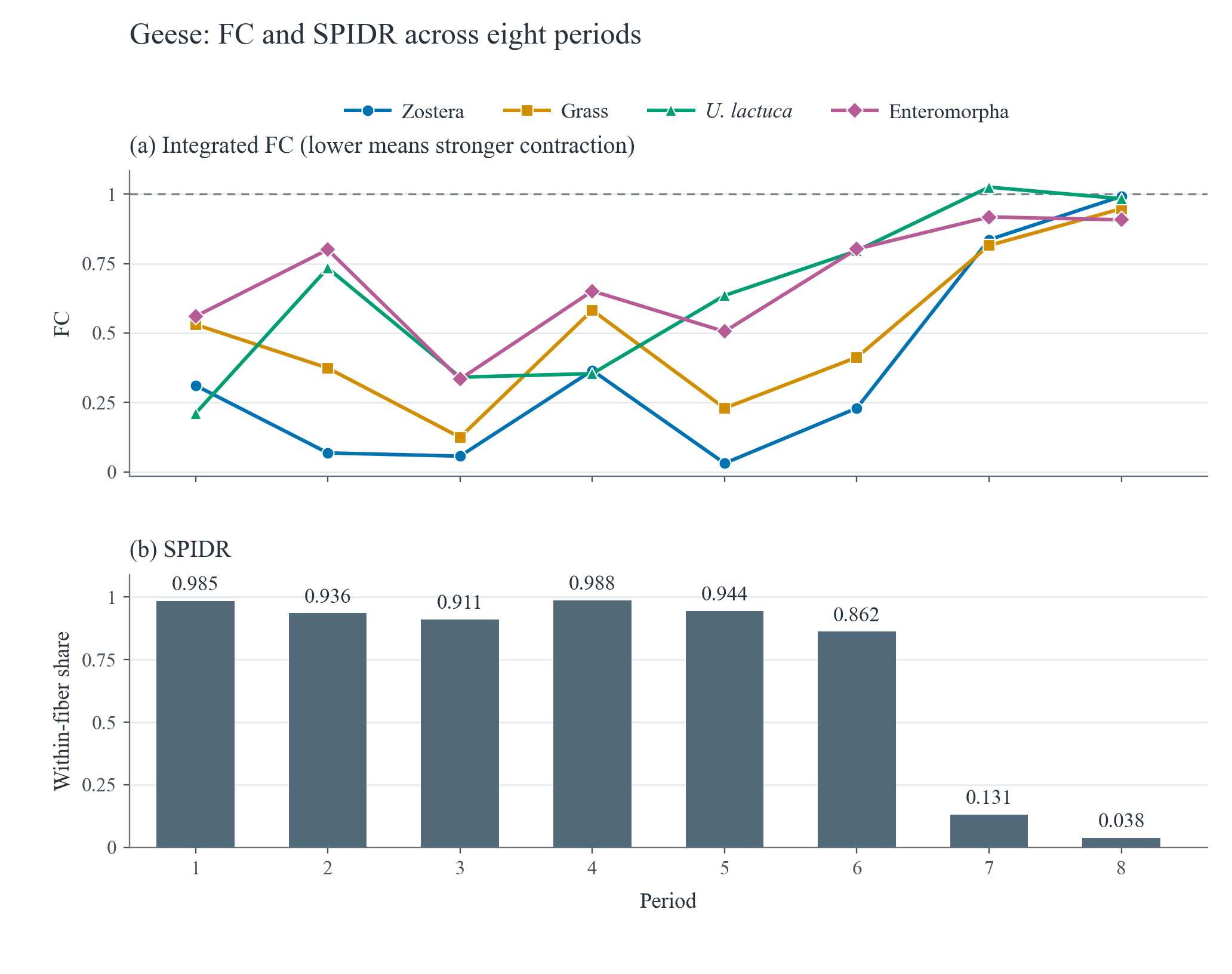}
\caption{Integrated FC for four dietary proportions (top) and SPIDR (bottom) in all eight Geese Period groups. Ratios are formed after averaging their component estimates over three training seeds. Estimates are untruncated.}
\label{fig:geese-fc-spidr}
\end{figure}

Figure~\ref{fig:geese-fc-spidr} shows integrated FC for the four dietary proportions and SPIDR for all eight separately fitted Period groups. Periods 1--6 have estimated within-fiber shares between $0.862$ and $0.988$, compared with $0.131$ for Period 7. The untruncated Period 8 estimate is $0.038$.

\FloatBarrier
\subsection{Non-Identifiability in ODE Models}
\label{app:predator}
\label{app:predator-computation}

The observation model and treatment-based data split are described in
Section~\SPIDRref{subsec:application-predator}. The prey are
\emph{Ephestia kuehniella} eggs. Both fits use independent exponential
priors with rate one on the positive parameters
$\btheta=(a,\tau,c)$.

The total, across-fiber, and within-fiber KL estimates corresponding to
the reported diagnostics are $1.1226$, $0.3980$, and $0.7246$ nats,
respectively.

\paragraph{Computational Details.}
The two posterior fits use Stan's NUTS sampler with four chains; anchor-power draws use slice sampling. The FC mean network uses an unrestricted output with affine target scaling; its variance output uses a scaled softplus.

\end{document}